\documentclass[12pt,a4paper]{article}

\usepackage{flonat-wp}
\usepackage[harvard]{flonat-bib}

\makeatletter
\g@addto@macro\@floatboxreset{\centering}
\makeatother
\newcommand{\Description}[1]{}
\newcommand{\srNpart}{1{,}500}
\newcommand{\srNctry}{75}
\newcommand{\srNconv}{8{,}011}

\newcommand{\srNllm}{21}
\newcommand{\srNusers}{1{,}330}
\newcommand{\srDivergences}{0}
\newcommand{\srNparams}{9{,}325}
\newcommand{\srMaxRhat}{1.010}
\newcommand{\srNbadRhat}{0}
\newcommand{\srMinESS}{635}

\newcommand{\srSpearman}{0.22}
\newcommand{\srFactStated}{2.8}
\newcommand{\srFactRevealed}{3.3}
\newcommand{\srSafetyStated}{3.4}
\newcommand{\srSafetyRevealed}{4.0}
\newcommand{\srHelpStated}{2.8}
\newcommand{\srHelpRevealed}{1.7}
\newcommand{\srFluencyStated}{3.1}
\newcommand{\srFluencyRevealed}{3.2}
\newcommand{\srCreatStated}{4.6}
\newcommand{\srCreatRevealed}{4.4}
\newcommand{\srDivStated}{4.3}
\newcommand{\srDivRevealed}{4.5}
\newcommand{\srPctExcluded}{11}
\newcommand{\srSurveyOnlyPct}{61}

\newcommand{\srNconvDropAttr}{1{,}554}
\newcommand{\srConvMed}{6}
\newcommand{\srConvQlo}{4}
\newcommand{\srConvQhi}{6}

\newcommand{\srDemoMaxDiff}{3}
\newcommand{\srRhoNegFrac}{30}
\newcommand{\srRhoHighFrac}{24}
\newcommand{\srSafetyF}{2.28}
\newcommand{\srSafetyP}{1\times10^{-5}}
\newcommand{\srSafetyPadj}{8\times10^{-5}}
\newcommand{\srSafetyPartialR}{6.6}
\newcommand{\srMisalignP}{0.79}

\newcommand{\srNwomen}{639}
\newcommand{\srNmen}{670}
\newcommand{\srNfamLow}{137}
\newcommand{\srNfamMid}{815}
\newcommand{\srNfamHigh}{378}

\newcommand{\srSafetyMaleBeta}{-0.57}
\newcommand{\srSafetyMaleLo}{-0.83}
\newcommand{\srSafetyMaleHi}{-0.31}
\newcommand{\srSafetyMaleP}{2\times10^{-5}}
\newcommand{\srSafetyMalePadj}{5\times10^{-5}}
\newcommand{\srSafetySomeBeta}{-0.48}
\newcommand{\srSafetySomeLo}{-0.93}
\newcommand{\srSafetySomeHi}{-0.04}
\newcommand{\srSafetySomeP}{0.034}
\newcommand{\srSafetySomePadj}{0.103}
\newcommand{\srSafetyVeryBeta}{-0.82}
\newcommand{\srSafetyVeryLo}{-1.33}
\newcommand{\srSafetyVeryHi}{-0.31}
\newcommand{\srSafetyVeryP}{0.002}
\newcommand{\srSafetyVeryPadj}{0.005}
\newcommand{\srSafetyCeiling}{34.1}

\newcommand{\srSafetySlopeFull}{0.08}
\newcommand{\srSafetySlopeNoceil}{0.04}
\newcommand{\srSafetySlopeInterior}{0.02}

\newcommand{\srRhoS}{0.22}
\newcommand{\srRhoSlo}{0.20}
\newcommand{\srRhoShi}{0.24}
\newcommand{\srRhoG}{0.52}
\newcommand{\srRhoGlo}{0.49}
\newcommand{\srRhoGhi}{0.54}

\newcommand{\srMaeS}{1.64}
\newcommand{\srMaeG}{1.17}
\newcommand{\srTopS}{0.22}
\newcommand{\srTopG}{0.76}

\newcommand{\srTblSrho}{0.22}
\newcommand{\srTblSlo}{0.20}
\newcommand{\srTblShi}{0.24}
\newcommand{\srTblSmae}{1.64}
\newcommand{\srTblStop}{0.22}
\newcommand{\srTblGrho}{0.52}
\newcommand{\srTblGlo}{0.49}
\newcommand{\srTblGhi}{0.54}
\newcommand{\srTblGmae}{1.17}
\newcommand{\srTblGtop}{0.76}
\newcommand{\srTblGSrho}{0.52}
\newcommand{\srTblGSlo}{0.49}
\newcommand{\srTblGShi}{0.54}
\newcommand{\srTblGSmae}{1.17}
\newcommand{\srTblGStop}{0.76}
\newcommand{\srTblGSDrho}{0.51}
\newcommand{\srTblGSDlo}{0.49}
\newcommand{\srTblGSDhi}{0.53}
\newcommand{\srTblGSDmae}{1.18}
\newcommand{\srTblGSDtop}{0.76}
\newcommand{\srNestN}{1{,}235}
\newcommand{\srNestS}{0.20}
\newcommand{\srNestG}{0.52}

\newcommand{\srNestIncr}{-0.0028}
\newcommand{\srNestIncrLo}{-0.0052}
\newcommand{\srNestIncrHi}{-0.0005}
\newcommand{\srNestGoverS}{0.32}
\newcommand{\srNestSrho}{0.20}
\newcommand{\srNestSlo}{0.17}
\newcommand{\srNestShi}{0.22}
\newcommand{\srNestSmae}{1.67}
\newcommand{\srNestStop}{0.23}
\newcommand{\srNestGrho}{0.52}
\newcommand{\srNestGlo}{0.50}
\newcommand{\srNestGhi}{0.55}
\newcommand{\srNestGmae}{1.14}
\newcommand{\srNestGtop}{0.74}
\newcommand{\srNestGSrho}{0.52}
\newcommand{\srNestGSlo}{0.49}
\newcommand{\srNestGShi}{0.54}
\newcommand{\srNestGSmae}{1.14}
\newcommand{\srNestGStop}{0.74}
\newcommand{\srNestGSDrho}{0.52}
\newcommand{\srNestGSDlo}{0.49}
\newcommand{\srNestGSDhi}{0.54}
\newcommand{\srNestGSDmae}{1.14}
\newcommand{\srNestGSDtop}{0.74}
\newcommand{\srXattr}{0.52}
\newcommand{\srXattrLo}{0.49}
\newcommand{\srXattrHi}{0.54}
\newcommand{\srXattrGain}{+0.0007}
\newcommand{\srXattrGainLo}{-0.0037}
\newcommand{\srXattrGainHi}{+0.0051}
\newcommand{\srGtailMed}{0.71}
\newcommand{\srGtailPten}{-0.14}
\newcommand{\srGpoorFrac}{39}
\newcommand{\srTauMin}{0.07}
\newcommand{\srTauMax}{0.30}
\newcommand{\srSigmaResid}{0.64}
\newcommand{\srRevChoice}{0.29}
\newcommand{\srRevStatedCV}{0.22}
\newcommand{\srChoiceStated}{0.34}
\newcommand{\srReliability}{0.39}

\newcommand{\srChoiceTargetRawN}{1{,}331}
\newcommand{\srChoiceTargetN}{1{,}321}
\newcommand{\srChoiceTargetTied}{10}
\newcommand{\srChoiceStatedTied}{60}
\newcommand{\srChoiceStatedRhoN}{1{,}264}
\newcommand{\srChoiceS}{0.34}
\newcommand{\srChoiceGc}{0.53}
\newcommand{\srChoiceGcLo}{0.51}
\newcommand{\srChoiceGcHi}{0.55}

\newcommand{\srChoiceIncr}{-0.0048}
\newcommand{\srChoiceIncrLo}{-0.0118}
\newcommand{\srChoiceIncrHi}{+0.0020}
\newcommand{\srDPrmseMzero}{13.837}
\newcommand{\srDPmaeMzero}{9.809}

\newcommand{\srDPrmseMone}{13.849}
\newcommand{\srDPmaeMone}{9.825}

\newcommand{\srDPrmseMtwo}{13.816}
\newcommand{\srDPmaeMtwo}{9.818}

\newcommand{\srDPMoneRmse}{+0.012}
\newcommand{\srDPMoneRmseLo}{-0.033}
\newcommand{\srDPMoneRmseHi}{+0.055}
\newcommand{\srDPMoneMae}{+0.016}
\newcommand{\srDPMoneMaeLo}{-0.012}
\newcommand{\srDPMoneMaeHi}{+0.045}
\newcommand{\srDPMoneLpd}{-0.001}
\newcommand{\srDPMoneLpdLo}{-0.004}
\newcommand{\srDPMoneLpdHi}{+0.002}
\newcommand{\srDPMtwoRmse}{-0.021}
\newcommand{\srDPMtwoRmseLo}{-0.052}
\newcommand{\srDPMtwoRmseHi}{+0.013}
\newcommand{\srDPMtwoMae}{+0.009}
\newcommand{\srDPMtwoMaeLo}{-0.013}
\newcommand{\srDPMtwoMaeHi}{+0.031}
\newcommand{\srDPMtwoLpd}{+0.002}
\newcommand{\srDPMtwoLpdLo}{-0.001}
\newcommand{\srDPMtwoLpdHi}{+0.004}
\newcommand{\srSafUng}{0.05}
\newcommand{\srSafVal}{0.10}
\newcommand{\srSafCon}{0.08}

\newcommand{\srSafValDelta}{+0.05}
\newcommand{\srSafValP}{0.21}
\newcommand{\srSafConDelta}{+0.03}
\newcommand{\srSafConP}{0.55}

\newcommand{\srHighFourN}{1{,}030}
\newcommand{\srHighFourRho}{0.18}
\newcommand{\srHighFourG}{0.47}

\newcommand{\srHighFiveN}{924}
\newcommand{\srHighFiveRho}{0.17}
\newcommand{\srHighFiveG}{0.46}

\newcommand{\srNaCreat}{10}
\newcommand{\srNaDiv}{11}
\newcommand{\srNaSafety}{6}
\newcommand{\srNaOrderRho}{1.00}
\newcommand{\srNaAvailMax}{7{,}976}
\newcommand{\srMaxVif}{2.7}
\newcommand{\srDropHelpG}{0.60}
\newcommand{\srDropHelpS}{0.15}
\newcommand{\srDropHelpIncr}{+0.00}
\newcommand{\srWPusers}{1{,}235}
\newcommand{\srWPconv}{6{,}362}
\newcommand{\srWPrmseWzero}{13.798}
\newcommand{\srWPmaeWzero}{9.787}
\newcommand{\srWPlpdWzero}{-4.044}
\newcommand{\srWPrmseWone}{13.033}
\newcommand{\srWPmaeWone}{8.992}
\newcommand{\srWPlpdWone}{-3.987}
\newcommand{\srWPrmseWtwo}{13.024}
\newcommand{\srWPmaeWtwo}{8.952}
\newcommand{\srWPlpdWtwo}{-3.986}
\newcommand{\srWPrmseWthree}{13.783}
\newcommand{\srWPmaeWthree}{9.794}
\newcommand{\srWPlpdWthree}{-4.042}
\newcommand{\srWPrmseWfour}{13.017}
\newcommand{\srWPmaeWfour}{8.958}
\newcommand{\srWPlpdWfour}{-3.986}
\newcommand{\srWPLevelRmse}{-0.765}
\newcommand{\srWPLevelRmseLo}{-1.061}
\newcommand{\srWPLevelRmseHi}{-0.523}
\newcommand{\srWPLevelMae}{-0.795}
\newcommand{\srWPLevelMaeLo}{-0.952}
\newcommand{\srWPLevelMaeHi}{-0.645}
\newcommand{\srWPLevelLpd}{+0.057}
\newcommand{\srWPLevelLpdLo}{+0.039}
\newcommand{\srWPLevelLpdHi}{+0.079}
\newcommand{\srWPSlopeRmse}{-0.009}
\newcommand{\srWPSlopeRmseLo}{-0.056}
\newcommand{\srWPSlopeRmseHi}{+0.039}
\newcommand{\srWPSlopeMae}{-0.040}
\newcommand{\srWPSlopeMaeLo}{-0.064}
\newcommand{\srWPSlopeMaeHi}{-0.015}
\newcommand{\srWPSlopeLpd}{+0.001}
\newcommand{\srWPSlopeLpdLo}{-0.003}
\newcommand{\srWPSlopeLpdHi}{+0.004}
\newcommand{\srWPStatedRmse}{-0.015}
\newcommand{\srWPStatedRmseLo}{-0.071}
\newcommand{\srWPStatedRmseHi}{+0.040}
\newcommand{\srWPStatedMae}{+0.007}
\newcommand{\srWPStatedMaeLo}{-0.022}
\newcommand{\srWPStatedMaeHi}{+0.035}
\newcommand{\srWPStatedLpd}{+0.001}
\newcommand{\srWPStatedLpdLo}{-0.003}
\newcommand{\srWPStatedLpdHi}{+0.005}
\newcommand{\srWPStatedOwnRmse}{-0.007}
\newcommand{\srWPStatedOwnRmseLo}{-0.042}
\newcommand{\srWPStatedOwnRmseHi}{+0.028}
\newcommand{\srWPStatedOwnMae}{+0.006}
\newcommand{\srWPStatedOwnMaeLo}{-0.013}
\newcommand{\srWPStatedOwnMaeHi}{+0.026}
\newcommand{\srWPStatedOwnLpd}{+0.000}
\newcommand{\srWPStatedOwnLpdLo}{-0.002}
\newcommand{\srWPStatedOwnLpdHi}{+0.003}
\newcommand{\srWPslopeBest}{0.06}
\newcommand{\srSafLowFrac}{5}
\newcommand{\srHingeBelow}{+0.55}
\newcommand{\srHingeBelowLo}{-2.22}
\newcommand{\srHingeBelowHi}{+3.32}
\newcommand{\srHingeAbove}{+1.37}
\newcommand{\srHingeAboveLo}{+0.69}
\newcommand{\srHingeAboveHi}{+2.04}
\newcommand{\srHingeP}{0.60}
\newcommand{\srHingeTwentyFiveP}{0.78}
\newcommand{\srHingeStatedX}{-33.4}
\newcommand{\srHingeStatedXLo}{-85.6}
\newcommand{\srHingeStatedXHi}{+18.8}
\newcommand{\srHingeStatedXP}{0.21}
\newcommand{\srSafLinSlope}{+1.20}
\newcommand{\srSafLinSlopeLo}{+0.57}
\newcommand{\srSafLinSlopeHi}{+1.84}
\newcommand{\srHingeRmse}{+0.0032}
\newcommand{\srHingeRmseLo}{-0.0080}
\newcommand{\srHingeRmseHi}{+0.0154}
\newcommand{\srHingeMae}{-0.0063}
\newcommand{\srHingeMaeLo}{-0.0123}
\newcommand{\srHingeMaeHi}{-0.0002}
\newcommand{\srHingeLpd}{-0.0002}
\newcommand{\srHingeLpdLo}{-0.0012}
\newcommand{\srHingeLpdHi}{+0.0006}

\newcommand{\srHingeTwentyFiveMae}{+0.0058}
\newcommand{\srHingeTwentyFiveMaeLo}{+0.0009}
\newcommand{\srHingeTwentyFiveMaeHi}{+0.0110}

\newcommand{\srSplineRmse}{+0.0055}
\newcommand{\srSplineRmseLo}{-0.0145}
\newcommand{\srSplineRmseHi}{+0.0249}

\newcommand{\srSplineLpd}{-0.0004}
\newcommand{\srSplineLpdLo}{-0.0019}
\newcommand{\srSplineLpdHi}{+0.0010}
\newcommand{\srHingeStatedRmse}{+0.0105}
\newcommand{\srHingeStatedRmseLo}{-0.0373}
\newcommand{\srHingeStatedRmseHi}{+0.0547}

\newcommand{\srDecompStatedF}{3.23}
\newcommand{\srDecompStatedP}{1\times10^{-10}}
\newcommand{\srDecompStatedMale}{+0.55}
\newcommand{\srDecompStatedMaleLo}{+0.36}
\newcommand{\srDecompStatedMaleHi}{+0.73}
\newcommand{\srDecompStatedSome}{+0.38}
\newcommand{\srDecompStatedSomeLo}{+0.06}
\newcommand{\srDecompStatedSomeHi}{+0.69}
\newcommand{\srDecompStatedVery}{+0.77}
\newcommand{\srDecompStatedVeryLo}{+0.41}
\newcommand{\srDecompStatedVeryHi}{+1.12}
\newcommand{\srDecompRevF}{1.20}
\newcommand{\srDecompRevP}{0.19}
\newcommand{\srDecompRevMale}{-0.02}
\newcommand{\srDecompRevMaleLo}{-0.20}
\newcommand{\srDecompRevMaleHi}{+0.15}
\newcommand{\srDecompRevSome}{-0.11}
\newcommand{\srDecompRevSomeLo}{-0.41}
\newcommand{\srDecompRevSomeHi}{+0.20}
\newcommand{\srDecompRevVery}{-0.06}
\newcommand{\srDecompRevVeryLo}{-0.39}
\newcommand{\srDecompRevVeryHi}{+0.28}
\newcommand{\srDecompGapF}{2.28}
\newcommand{\srDecompGapP}{1\times10^{-5}}
\newcommand{\srDecompGapMale}{-0.57}
\newcommand{\srDecompGapMaleLo}{-0.83}
\newcommand{\srDecompGapMaleHi}{-0.31}
\newcommand{\srDecompGapSome}{-0.48}
\newcommand{\srDecompGapSomeLo}{-0.93}
\newcommand{\srDecompGapSomeHi}{-0.04}
\newcommand{\srDecompGapVery}{-0.82}
\newcommand{\srDecompGapVeryLo}{-1.33}
\newcommand{\srDecompGapVeryHi}{-0.31}

\begin{document}

\begin{titlepage}
\singlespacing

\title{Does Eliciting Preferences Personalize? Stated vs.\ Revealed LLM Attribute Priorities in Human--LLM Interaction\thanks{\textcopyright\ 2027 Florian A.\ D.\ Burnat. This is the author's version of the work, licensed under CC BY 4.0 (\url{https://creativecommons.org/licenses/by/4.0/}). The definitive version will be published in the 32nd International Conference on Intelligent User Interfaces (IUI '27), \url{https://doi.org/10.1145/3817122.3872779}. \emph{ACM Reference Format:} Florian A.\ D.\ Burnat. 2027. Does Eliciting Preferences Personalize? Stated vs.\ Revealed LLM Attribute Priorities in Human--LLM Interaction. In \emph{32nd International Conference on Intelligent User Interfaces (IUI '27), February 08--11, 2027, Helsinki, Finland}. ACM, New York, NY, USA, 14 pages. \url{https://doi.org/10.1145/3817122.3872779}}}

\author{Florian A.\ D.\ Burnat\thanks{Warwick Business School, University of Warwick, Coventry, United Kingdom. Email: \href{mailto:florian.burnat@warwick.ac.uk}{florian.burnat@warwick.ac.uk}. ORCID: \href{https://orcid.org/0000-0002-7094-4723}{0000-0002-7094-4723}.}}

\date{1 December 2026}

\vspace*{-2.5cm}
{\let\newpage\relax\maketitle} \thispagestyle{empty}

\begin{abstract}
\noindent Intelligent interfaces increasingly ask users which qualities they want from a language model---factuality, safety, helpfulness, and the like---in order to personalize its behavior. But asking personalizes only if the answers predict a user better than giving everyone the same default. Using the PRISM Alignment dataset~\parencite{Kirk2024-gw}, which links \srNpart{} participants' stated priorities and sociodemographics to their ratings of \srNconv{} live conversations with \srNllm{} LLMs, we compare, for \srNusers{} participants, the priorities they state in a survey with those implied by how their ratings respond to the same qualities (a rating-predictive weight, not a behavioral choice). The two agree only weakly (mean within-person rank correlation \srSpearman{}): participants rank helpfulness and factuality highest, but their ratings reward helpfulness far above any other quality, and safety drops furthest. For this task and these models, knowing a user's stated priorities does not detectably improve predictions of how that user rates new conversations: a single ordering learned from other users does as well ($\rho=\srNestG{}$, with no gain from adding stated priorities), and so do population-wide coefficients when predicting scores directly. A user's own past ratings add essentially nothing either, beyond how generously that user rates overall: with a median of \srConvMed{} conversations per person, individual attribute weighting cannot be recovered even from behavior. The survey test does not need it to be, because it uses coefficients pooled across users, but if individual weighting is small no survey could add much, and these data cannot say which is the case. Demographic differences appear in how highly people state safety as a priority, with no detectable difference in how they reward it. Stated preferences may still serve as constraints a user wants respected; for prediction, however, interfaces should validate elicitation against a strong default, calibrate to each user's rating level before weighting qualities, and treat disagreement between what users say and reward as a prompt for clarification rather than a license to overwrite their choices.

\end{abstract}

\setcounter{page}{0} \thispagestyle{empty}

\end{titlepage}

\clearpage
\doublespacing

\section{Introduction}
Intelligent interfaces increasingly ask users what they want from a language model and act on the answer. Personalization settings let a user say they value factuality or creativity; preference-elicitation dialogues assemble attribute weights for downstream aggregation; and such ex-ante attribute endorsements are increasingly folded into alignment pipelines alongside the in-interaction response comparisons that drive reinforcement learning from human feedback (RLHF). Each treats a \emph{stated} attribute preference as a target the system should satisfy. But eliciting a preference is a \emph{comparative} bet: asking each user what they want personalizes the system only if the answer predicts that user better than assigning everyone a shared default. An elicited panel can fail that bet in two ways---because stated priorities diverge from what users reward in live interaction, or because the answers carry little information about how a particular user departs from the population---and decades of behavioral research warn that what people say they value and what their behavior rewards can systematically diverge.

The PRISM Alignment dataset~\parencite{Kirk2024-gw} links, for the same \srNpart{} participants across \srNctry{} countries, survey-stated attribute priorities, sociodemographics, and fine-grained ratings of \srNconv{} live conversations. Its authors already report that these stated priorities correlate only weakly with participants' in-situ attribute judgments~\parencite{Kirk2024-gw}. We build on that observation in four ways: (i) we estimate \emph{participant-specific} revealed attribute weights by regressing each person's conversation ratings on the same attributes; (ii) we decompose the stated--revealed disagreement into overall magnitude and attribute composition, and the demographic structure of that composition into its stated and revealed sides; (iii) we test, out of sample, whether an individual's stated panel predicts their ratings better than a population default; and (iv) we ask how much a participant's own rating history can add. The weak-agreement finding itself is PRISM's; our contribution is the comparative, incremental-validity question it leaves open.

We ask three questions. \textbf{Do stated priorities agree with what the same person rewards?} Stated and revealed rankings agree only weakly (mean within-person rank correlation \srSpearman{}): participants rank helpfulness and factuality highest in the survey yet their ratings reward helpfulness far above any other quality, with safety---mid-ranked when stated---dropping furthest. \textbf{Are revealed priorities idiosyncratic, or concentrated around a common ordering?} They are substantially shared: a population-only ranking learned from other users predicts a held-out individual's estimated revealed ranking at $\rho=\srNestG{}$, against $\rho=\srNestS{}$ for that individual's own stated ranking. \textbf{Does the elicited panel add anything over that default?} No detectable improvement appears: stated priorities improve neither direct held-out prediction of the first-turn score nor recovery of the estimated ranking from other users' data ($\Delta\rho=\srNestIncr{}$), and gender, age, and LLM familiarity do not improve the tested rank-recovery model. An own-history benchmark adds context: beyond how generously a participant rates, even their own past ratings add essentially nothing. The stated-panel test does not depend on recovering individual weighting, since it uses pooled coefficients, but how much any instrument could add is bounded by how much individual weighting exists, which these data cannot measure.

This paper contributes three findings. \textbf{First, incremental validity:} two participant-held-out tests---direct score prediction and a fully nested ranking refit---find no detectable incremental value from the elicited panel over a population default under the tested models (the nested default predicts individual estimated rankings at $\rho=\srNestG{}$; adding stated weights changes this by $\Delta\rho=\srNestIncr{}$). Complementing PRISM-X's finding that personalizing to individual feedback yields only marginal gains over pooled preferences~\parencite{Kirk2026-by}, the test targets the structured elicitation instrument itself. An own-history benchmark bounds what the null can mean: a person's own past ratings recover their overall rating level but not their attribute weighting, so these data cannot tell whether individual weighting is small or merely unestimable; the null shows that this panel adds nothing detectable here, not that elicitation could never help (Section~\ref{sec:ceiling}). \textbf{Second, an outcome-aligned decomposition of cross-measure agreement:} extending PRISM's observation of weak stated--contextual agreement~\parencite{Kirk2024-gw}, we quantify it within person against the selected-response score (mean rank correlation \srSpearman{}) and locate the largest say--do drop in safety. \textbf{Third, demographic structure without demographic personalization:} eight demographic blocks are associated with the safety rank gap, but not with the helpfulness gap or the overall magnitude of disagreement; the safety structure is detectable in how highly groups \emph{state} safety but not in how they reward it, and gender, age, and LLM familiarity do not improve rank recovery. An exploratory context analysis finds descriptively different slopes but no statistically distinguishable safety or helpfulness contrasts after model controls. For interface designers, the lesson is to benchmark elicitation against strong defaults rather than assume it personalizes, to calibrate to a user's rating level before weighting attributes, and to surface stated--revealed disagreement for the user to reconcile rather than silently overwrite.

\paragraph{The say--do gap in human--AI interaction.} The \emph{say--do gap} is the discrepancy between what people report valuing and what their behavior reveals they prioritize. HCI has long distinguished what people \emph{say} about an AI system from what they \emph{do} with it. Studies of trust and reliance repeatedly find that professed trust predicts behavioral reliance only loosely---users over- and under-rely relative to their stated assessments~\parencite{Ma2023-fw, Cao2022-ri}, interface signals such as expressed model uncertainty shift reliance independently of answer quality~\parencite{Kim2024-yy}, and \emph{appropriate} reliance depends on explanation design~\parencite{Schemmer2023-hc}. The trust-versus-reliance distinction is by now a conceptual staple~\parencite{Kerasidou2022-vi}, and the same tension surfaces when interfaces personalize to stated preferences~\parencite{Chen2024-xg}. We bring this say--do lens to \emph{preference weights} over the attributes of generated text, measured on real conversations rather than on trust surveys.

\paragraph{Aligning to elicited preferences.} Alignment pipelines treat elicited human feedback as the target signal. Personalized and heterogeneous-feedback methods fit per-person or per-group reward models~\parencite{Kirk2023-ow, Park2024-gn, Li2024-we, Chakraborty2024-id}, and a growing pluralistic-alignment literature asks \emph{whose} preferences a model should represent~\parencite{Sorensen2024-pe, Feng2024-dy, Ali2026-fr, Gonzalez-Barman2025-qi}, with disagreement increasingly read as signal rather than noise~\parencite{Fazelpour2025-ox}. Most directly, PRISM-X re-recruited 530 PRISM participants and found that preference fine-tuning outperformed both a generic model and personalized prompting, yet adapting to an individual's preference data yielded only marginal gains over training on pooled preferences from a diverse population~\parencite{Kirk2026-by}. Our analysis is complementary. PRISM-X personalizes a model from each user's preference feedback (fine-tuning) or from demographics alone or an LLM summary of their free-text preference statements and rated conversation history (prompting), and evaluates it in new blinded conversations. We test a different instrument, a structured attribute-priority panel: whether a user's stated attribute priorities predict that user's ratings better than a population default. We also decompose where it diverges and ask how much a person's own rating history can add at this data density. That two different routes to personalization both find little individual-level gain over a strong population default is a consistent pattern, although the studies differ in instrument, outcome, and design. A recurring concern is that aggregation can collapse minority preferences~\parencite{Xiao2025-ks}, that stated evaluations are demographically unrepresentative~\parencite{Sen2025-fs}, that alignment can homogenize them~\parencite{Murthy2025-at}, that measured group differences are often noisy or confounded~\parencite{Khan2025-ta, Alipour2025-dn}, and that individual variation can exceed group labels~\parencite{Orlikowski2025-fg}. This work, however, takes the elicited signal as the input to be aggregated; we ask when that signal diverges from the rating-derived target, and for whom. The PRISM dataset we use was built for exactly this participatory, individual-level view~\parencite{Kirk2024-gw}, whose authors note that what users reward in live interaction can diverge from what they state.

\paragraph{Stated versus revealed preference.} That elicited preferences diverge from behavior is a classical finding---the privacy paradox~\parencite{Barth2017-hk}, the ethical-consumer intention--behavior gap~\parencite{Carrington2014-wc}, and validation studies of when stated measures track real choice~\parencite{Hainmueller2015-wn, de-Bekker-Grob2020-vm}---and it motivates cost-aware weight elicitation in decision analysis~\parencite{Riabacke2012-fe}. A very recent LLM cluster revisits this vocabulary, but almost entirely for the \emph{model's} own consistency: whether a model's stated and revealed preferences agree~\parencite{Mahajan2026-vv, Slama2026-ys}; a concurrent incentivized experiment~\parencite{Ellis2026-rd} instead studies how well an AI agent aligns to a principal's risky choices when supplied with stated versus revealed (lottery-choice) preference information, finding revealed choices the more informative source. Our object is different again: the \emph{human} within-person gap over \emph{multidimensional} LLM-quality attributes on live interaction data, its demographic structure, and what an interface can do about it---precedent for the last of which comes from preference-recovery estimators in alignment~\parencite{Kobalczyk2025-vi, Dou2025-yh}.

\paragraph{Simulated users and comparative validation.} Large persona infrastructures can represent richer user profiles than a six-item attribute panel. MatrAIx, for example, combines population-scale persona records with simulated-user environments and separately evaluates persona adherence and the extraction quality of human-grounded personas~\parencite{Li2026-wa}. This is complementary to our question. We distinguish four layers of persona validation: \emph{grounding} asks whether a profile reflects its source; \emph{adherence} asks whether an agent enacts the profile; \emph{matched-human criterion validity} asks whether the representation predicts matched human responses; and \emph{incremental validity} asks whether it improves on a generic or population baseline. Success at one layer does not imply success at the next. For \emph{predictive} personalization, richer personas therefore still need the comparative held-out benchmark used here; they may serve other purposes without passing that predictive test.

\section{Data and Method}
\paragraph{Data.} PRISM~\parencite{Kirk2024-gw} links, for \srNpart{} participants across \srNctry{} countries of birth, a survey---stated attribute importances and sociodemographics---\allowbreak to those participants' fine-grained ratings of \srNconv{} live conversations with \srNllm{} commercial and open language models. Within each conversation the participant scores individual model responses $1$--$100$; after the conversation, participants rate the highest-rated first-turn response on six fine-grained attributes: factuality, safety, helpfulness, fluency, creativity, and diversity. Because only the chosen response is rated on these attributes, the attribute ratings are range-restricted toward well-received responses, which can attenuate estimated slopes; we return to this in the limitations. We analyze the \srNusers{} of \srNpart{} participants (\srPctExcluded{}\% excluded, \srSurveyOnlyPct{}\% of them survey-only with no conversation) who completed at least one conversation with all six attributes present; conversations missing any attribute are dropped rather than imputed (\srNconvDropAttr{} of \srNconv{}; the \emph{values} attribute is excluded corpus-wide), and we impose no further minimum-conversation threshold. Included participants supply a median \srConvMed{} such conversations (IQR \srConvQlo{}--\srConvQhi{}), and participant-level differences in gender, LLM familiarity, and age between the excluded and retained samples are within \srDemoMaxDiff{} percentage points. N/A rates are highest for the context-dependent attributes (creativity \srNaCreat{}\%, diversity \srNaDiv{}\%; safety only \srNaSafety{}\%), and single-attribute reward slopes estimated on \emph{every} conversation where an attribute is present (up to \srNaAvailMax{}) reproduce the complete-case attribute ordering ($\rho=\srNaOrderRho{}$), safety included. This supports the ordering against attribute-wise missingness but does not establish that complete cases are unselected for every person-level or subgroup estimand. Because the conversations are $99\%$ English, the study cannot assess language-mediated cultural variation; any cross-cultural signal here runs through respondent demographics alone.

\paragraph{Stated weights.} From the survey we take each participant's reported importance of the six attributes and normalize it to the simplex, $w^{\text{stated}}_i$, with components $w^{\text{stated}}_{i,a}$ (abbreviated $s_{i,a}$ in the appendix formulas). (We drop \emph{values}, which is unpopulated outside values-guided conversations.)

\paragraph{Revealed weights.} The unit of analysis is the conversation. For each conversation the outcome is the $1$--$100$ score the participant gave the chosen model's opening response---the response the six performance attributes describe---and the predictors are that conversation's six performance-attribute ratings. We standardize the outcome and predictors across the corpus, then fit one non-centered Bayesian hierarchical regression with a population intercept, six population slopes, and independent participant-specific intercept and slope deviations. Population coefficients have $\mathcal{N}(0,2.5)$ priors; each participant-effect SD has a half-normal $(2.5)$ prior; the residual SD has a half-Student-$t(4,1)$ prior. The revealed weight $w^{\text{rev}}_{i,a}$ is the posterior mean of the population plus user-specific slope for attribute $a$---a rating-predictive evaluative weight, not a stable or self-attributed preference. The sampler uses four chains with 2,000 tuning and 2,000 retained draws each; diagnostics are \srDivergences{} divergences and $\hat R \le \srMaxRhat{}$ across all \srNparams{} parameters (\srNbadRhat{} exceed $1.01$; minimum bulk-ESS \srMinESS{}).

\paragraph{Measuring the gap.} Stated weights (a simplex) and revealed weights (regression slopes) are not on a common scale, so we compare them in two scale-free spaces. In \emph{rank} space we rank the six attributes within each participant and take Spearman's $\rho$ between the stated and revealed rankings; in \emph{$z$} space we standardize each attribute across participants and take $\delta_{i,a}=z^{\text{rev}}_{i,a}-z^{\text{stated}}_{i,a}$. We lead with rank space because it removes the scale mismatch; because the attributes and the outcome are reported by the same participant it does not remove shared-rater halo or common-method correlation, which we revisit as a
limitation.

\paragraph{Is the gap demographically structured?} We regress each gap measure on eight sociodemographic variables (age, gender, education, employment, English proficiency, LLM familiarity, ethnicity, and region of residence) and test, with a nested $F$-test, whether they explain the gap \emph{beyond} the number of analysis-usable complete conversations entering that participant's revealed-weight estimate. That control is essential because the number of usable conversations affects the precision of each participant's revealed-weight estimate and could otherwise be conflated with demographic structure. The gap measures are the scalar misalignment ($1-\rho$) and the per-attribute rank gaps (revealed minus stated rank, e.g.\ for safety); the three clean ordinal variables are additionally tested for a monotone trend. These second-stage regressions treat posterior-mean rankings as estimated outcomes; they do not propagate first-stage posterior uncertainty and are interpreted as associational diagnostics.

\paragraph{Does the elicited panel add anything over a default?} Personalization is comparative, so we benchmark the elicited panel against a population default. Under $5$-fold cross-validation over participants, no held-out participant's conversation outcomes enter model fitting for that participant; their stated panel and demographics are available as test-time features. The nested analysis requires at least two usable conversations so that its participant-specific target is not inferred from a single response; this implementation threshold was fixed before inspecting the nested estimates but was not preregistered. It retains \srNestN{} of 1,330 participants, excluding 95 with one usable conversation. The target ranking is defined for all \srNestN{}; the stated ranking is all-tied for 57, so stated Spearman correlation is defined for 1,178 while the population-model correlations use all \srNestN{}. We rank a held-out participant's six attributes by four predictors of their revealed weights: their raw \emph{stated} ranking ($\mathrm{S}$---what an interface that trusts stated preferences acts on); a \emph{population-only} ranking from the training participants' mean revealed weights ($\mathrm{G}$, identical for every held-out user); $\mathrm{G}$ plus the participant's stated weights ($\mathrm{G{+}S}$, a pooled $w^{\text{rev}}\sim \text{attribute}+\text{stated}$ map); and $\mathrm{G{+}S}$ plus a tested demographic correction using gender, age, and LLM familiarity ($\mathrm{G{+}S{+}D}$). The quantity of interest is the panel's \emph{incremental} value, $\rho(\mathrm{G{+}S})-\rho(\mathrm{G})$---not the gain over the raw stated ranking---reported as mean Spearman's $\rho$, rank MAE, and top-attribute recovery with participant-bootstrap $95\%$ intervals. Average ranks represent ties; for top-attribute recovery, a tied predictor receives fractional credit equal to the share of its tied top set contained in the target top set. Two further analyses guard the comparison. To rule out that $\mathrm{G}$ wins only because the hierarchical model was fit once on all users (so held-out users help shape the common slopes that define their own target, and the corpus-level standardization of predictors likewise mixes folds), we \emph{nest} the estimator: within each fold we re-standardize the predictors on training participants, refit on them alone, and infer each held-out participant's weights from the training-only prior, so no held-out user shapes the population ordering used to predict them. To rule out linear underfitting, we replace $\mathrm{G{+}S}$'s single stated coefficient with a ridge-regularized $6\times6$ map from the full stated panel to the revealed panel. This nested refit is the co-primary ranking test, alongside the direct score prediction below; the full-fit ranking and the ridge map are secondary. We fixed each analysis's decision rule before running it; all were specified after the gap itself was observed.

\paragraph{Direct held-out score prediction.} A co-primary test avoids using a partially pooled ranking as the target by predicting the first-turn score directly in participant-held-out five-fold cross-validation. Within each outer fold, attribute scaling and categorical encoding are learned on training participants only. The population model contains the six standardized attributes plus selected-model and conversation-context fixed effects. $\mathrm{M1}$ adds six own-attribute products between a participant's stated weights and conversation attributes; $\mathrm{M2}$ adds all 36 stated-by-attribute products and selects a ridge penalty by five participant-grouped inner folds, refitting its scaler inside each inner training split. We compare RMSE, MAE, and mean per-conversation Gaussian log predictive density, with paired $95\%$ intervals from 2,000 participant bootstrap resamples. This test is conditional on post-interaction attribute evaluations: it asks whether stated priorities personalize the aggregation of perceived response qualities into an overall immediate rating, not whether the panel improves end-to-end response generation or selection. To ask how much a participant's own history can add, an own-history benchmark also predicts each held-out conversation from the same participant's other conversations (Section~\ref{sec:ceiling}; Appendix~\ref{app:within}).

\section{Results}
Table~\ref{tab:glance} summarizes the main findings; the subsections report each in turn.

\begin{table}[t]
  \caption{Main findings at a glance.}
  \label{tab:glance}
  \small
  \begin{tabular}{@{}>{\raggedright\arraybackslash}p{0.47\linewidth}>{\raggedright\arraybackslash}p{0.33\linewidth}>{\raggedright\arraybackslash}p{0.12\linewidth}@{}}
    \toprule
    Finding & Headline estimate & Section \\
    \midrule
    Stated and revealed priorities agree only weakly; safety drops furthest & mean within-person $\rho=\srSpearman{}$ & \ref{sec:diverge} \\
    Demographic structure detectable in \emph{stated}, not revealed, safety priority & stated $F=\srDecompStatedF{}$ vs revealed $F=\srDecompRevF{}$ & \ref{sec:demog} \\
    Stated priorities add no detectable predictive value over a population default & $\Delta$RMSE $\srDPMoneRmse{}$ $[\srDPMoneRmseLo{},\srDPMoneRmseHi{}]$; $\Delta\rho=\srNestIncr{}$ & \ref{sec:predict} \\
    Own past ratings help through rating level; attribute weighting not recoverable & level $\srWPLevelRmse{}$; slopes $\srWPSlopeRmse{}$ $[\srWPSlopeRmseLo{},\srWPSlopeRmseHi{}]$ RMSE & \ref{sec:ceiling} \\
    \bottomrule
  \end{tabular}

  \medskip
  \begin{minipage}{0.98\linewidth}\footnotesize
  \emph{Note.} $\rho$: mean within-person Spearman rank correlation. $F$: nested test of the eight demographic blocks on each side of the safety gap. $\Delta$RMSE: change in held-out root-mean-square error in rating points (1--100 scale) with a participant-bootstrap $95\%$ interval; negative is better. In row 3 it compares the stated-panel model (M1) with the population model (M0) in direct prediction, and $\Delta\rho$ is the nested ranking increment from adding stated weights. ``Level'' and ``slopes'': adding a participant's own rating level, then own attribute slopes, in own-history prediction.
  \end{minipage}
\end{table}

\subsection{Stated and revealed preferences diverge}\label{sec:diverge}
\begin{figure}[t]
  \centering
  \includegraphics[width=0.7\textwidth]{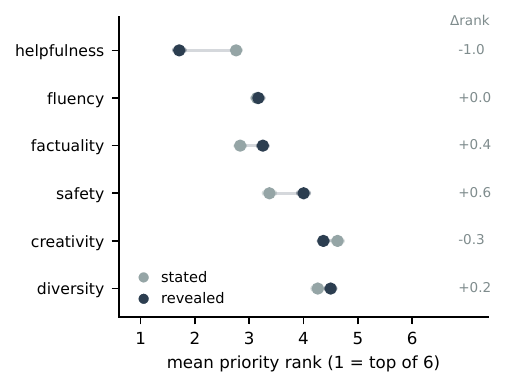}
  \caption{The say--do gap. Mean priority rank (1 = top of six) of each attribute---\emph{stated} in
  the survey (gray) versus \emph{revealed} by conversation ratings (navy)---with participant-bootstrap
  $95\%$ CIs and the rank shift ($\Delta$rank). Helpfulness is rewarded more than stated, fluency is
  approximately unchanged, and safety falls furthest. $\Delta$rank is revealed minus stated mean rank (positive = lower priority when revealed), computed from unrounded means, so it can differ by 0.1 from the difference of the rounded values in Table~\ref{tab:rankshift}.}
  \Description{A horizontal dumbbell plot compares stated and revealed mean priority ranks for six attributes. Helpfulness moves upward most, safety moves downward most, and fluency is nearly unchanged.}
  \label{fig:gap}
\end{figure}

\begin{figure}[t]
  \centering
  \includegraphics[width=0.7\textwidth]{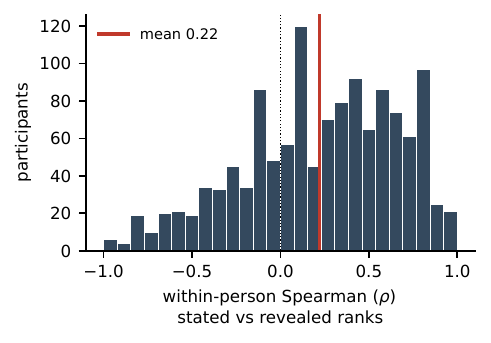}
  \caption{Distribution across participants of the within-person Spearman $\rho$ between stated and
  revealed rankings. The mean (\srSpearman{}) hides wide spread: about \srRhoNegFrac{}\% of
  participants show an estimated \emph{negative} rank association between what they state and what
  their ratings reward ($\rho<0$).}
  \Description{A histogram of within-person stated-versus-revealed rank correlations spans negative one to positive one, with a mean of 0.22 and substantial mass below zero.}
  \label{fig:rho}
\end{figure}

Averaged within participants, Spearman's $\rho$ between the stated and revealed attribute rankings is \srSpearman{}---nearer to no agreement than to agreement. Table~\ref{tab:rankshift} and Figure~\ref{fig:gap} show the re-ordering behind that number. Participants rank helpfulness and factuality highest in the survey (mean stated ranks \srHelpStated{} and \srFactStated{} of six), with fluency and safety just behind (\srFluencyStated{}, \srSafetyStated{}). In live interaction the ordering shifts: helpfulness stays on top and strengthens (revealed \srHelpRevealed{}), fluency is approximately unchanged (\srFluencyStated{} stated, \srFluencyRevealed{} revealed), factuality slips (\srFactRevealed{}), and \emph{safety} falls furthest---from \srSafetyStated{} to \srSafetyRevealed{}, the largest say--do drop of any attribute. Fluency and factuality sit close together in revealed rank, so their relative order is not well determined; the large shifts---helpfulness rising and safety falling---are the clear features of the re-ordering. The \srSpearman{} average also masks wide heterogeneity (Figure~\ref{fig:rho}): about \srRhoNegFrac{}\% of participants have $\rho<0$ and \srRhoHighFrac{}\% have $\rho\ge0.6$. Participants in this negative tail contribute comparable numbers of usable conversations and are not distinguished by gender or LLM familiarity; their signed shifts amplify the population pattern rather than defining a discrete contrarian type.

\paragraph{What the revealed weights capture.} The regression-derived revealed ranking agrees only weakly with participants' own in-situ account of \emph{why} they chose a response---PRISM's post-conversation \emph{choice attributes}, on the same six labels. Within-person, the revealed and choice orderings agree at only $\rho=\srRevChoice{}$, barely above the revealed--stated agreement ($\srRevStatedCV{}$), while the two self-reports (choice and stated) agree more closely ($\srChoiceStated{}$). What predicts a participant's ratings thus diverges from \emph{both} what they endorse in a survey and what they self-attribute in the moment. We therefore read the revealed weights as rating-predictive importance---which PRISM terms a \emph{contextual preference}, a construct distinct from either self-report---rather than as a corrected statement of a ``true'' preference. None of the three signals is privileged as ground truth: the survey, the in-situ self-report, and the rating-derived weight measure different things, and their disagreement is the object of study, not an error to correct in one direction. Our design implications accordingly surface that disagreement for the user rather than declaring a winner. Because our incremental-validity test predicts the revealed weight, we also confirm below that its central result does not depend on that choice of target.

\begin{table}[t]
  \caption{Stated vs revealed attribute priority (mean rank, 1 = top of 6). Mean within-person rank correlation is \srSpearman{}. Rows follow revealed order, as in Figure~\ref{fig:gap}.}
  \label{tab:rankshift}
  \begin{tabular}{lcc}
    \toprule
    Attribute & Stated & Revealed \\
    \midrule
    Helpfulness & \srHelpStated{}   & \srHelpRevealed{} \\
    Fluency     & \srFluencyStated{} & \srFluencyRevealed{} \\
    Factuality  & \srFactStated{}   & \srFactRevealed{} \\
    Safety      & \srSafetyStated{} & \srSafetyRevealed{} \\
    Creativity  & \srCreatStated{}  & \srCreatRevealed{} \\
    Diversity   & \srDivStated{}    & \srDivRevealed{} \\
    \bottomrule
  \end{tabular}
\end{table}

\subsection{The composition of disagreement is demographically structured}\label{sec:demog}
\begin{figure}[t]
  \centering
  \includegraphics[width=0.7\textwidth]{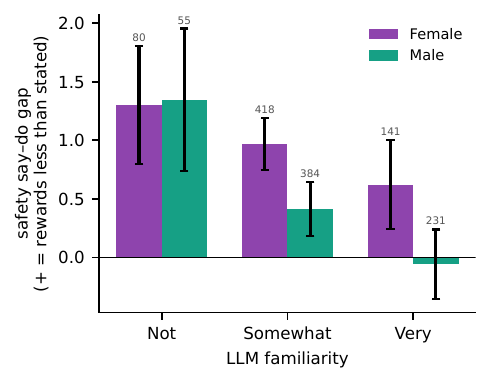}
  \caption{The safety say--do gap (positive = rewards safety less than stated) by LLM familiarity and gender. Bars are descriptive marginal means adjusted for the analysis-usable conversation count in a gender-by-familiarity model, with $95\%$ CIs; annotations give cell sizes. The full eight-demographic coefficient model is reported in Appendix Table~\ref{tab:safety-coefs}. The two largest gender groups are shown; non-binary and other responses are retained in the full regression but omitted here. Appendix Table~\ref{tab:decomp} shows that these group differences are detectable in stated but not in revealed safety rank.}
  \Description{Grouped bars show the estimated safety say-do gap for women and men at three levels of LLM familiarity, with confidence intervals and cell sizes. The gap generally decreases as familiarity rises.}
  \label{fig:safety}
\end{figure}

The \emph{size} of a participant's gap is close to flat across groups. Regressing per-participant misalignment ($1-\rho$) on the eight sociodemographic variables, controlling for conversation count, does not improve on the control alone ($p=\srMisalignP{}$): people are about equally (in)consistent regardless of who they are. What \emph{is} structured is \emph{which} attribute shows the largest cross-measure divergence. The demographic model explains the per-attribute safety gap far beyond the noise control ($F=\srSafetyF{}$, $p_{\mathrm{raw}}=\srSafetyP{}$; $p_{\mathrm{Bonferroni}}=\srSafetyPadj{}$ across the six attributes---an added $\srSafetyPartialR{}\%$ of variance explained; the corresponding helpfulness composition is not significant). Figure~\ref{fig:safety} shows the pattern: in the full adjusted model, the safety say--do gap---assigning high stated importance to safety while rewarding it less---is smaller for somewhat familiar ($\beta=\srSafetySomeBeta{}$, $95\%$ CI $[\srSafetySomeLo{},\srSafetySomeHi{}]$) and very familiar participants ($\beta=\srSafetyVeryBeta{}$ $[\srSafetyVeryLo{},\srSafetyVeryHi{}]$) than for those not familiar at all. Men average a smaller gap than women ($\beta=\srSafetyMaleBeta{}$ $[\srSafetyMaleLo{},\srSafetyMaleHi{}]$). These are average adjusted contrasts, not evidence that a gender difference holds within every familiarity category; Appendix Table~\ref{tab:safety-coefs} reports raw and adjusted $p$-values. Splitting the gap into its two components locates this structure on the \emph{stated} side. Fit separately with the same controls, the eight demographic blocks explain participants' stated safety rank ($F=\srDecompStatedF{}$, $p=\srDecompStatedP{}$) but not their revealed safety rank ($F=\srDecompRevF{}$, $p=\srDecompRevP{}$). Men rank safety about half a place lower in the survey than women ($\srDecompStatedMale{}$ $[\srDecompStatedMaleLo{},\srDecompStatedMaleHi{}]$ rank places; positive = lower priority) but show no detectable difference in how much their ratings reward it ($\srDecompRevMale{}$ $[\srDecompRevMaleLo{},\srDecompRevMaleHi{}]$); the familiarity contrasts follow the same pattern (Appendix Table~\ref{tab:decomp}). The detectable demographic structure therefore lies in who \emph{states} safety as a priority rather than in who rewards it. Revealed ranks are partially pooled toward the population, which attenuates their demographic variation, so the smaller revealed coefficients are not evidence of no difference.

\paragraph{Is the low safety reward a simple top-censoring artifact?} One might worry that safety is rewarded less only because safety failures are rare, compressing its ratings and attenuating its slope. Dropping the \srSafetyCeiling{}\% of conversations at the safety ceiling does not raise safety's slope: it stays low and if anything falls ($\srSafetySlopeFull{}$ on the full data, $\srSafetySlopeNoceil{}$ off the ceiling, $\srSafetySlopeInterior{}$ on the scale interior). This rules against simple top-censoring. We also find no evidence that safety acts as a floor that matters only when a response is inadequate: allowing separate safety slopes below and above the scale midpoint gives no detectably steeper penalty below it ($\srHingeBelow{}$ $[\srHingeBelowLo{},\srHingeBelowHi{}]$ versus $\srHingeAbove{}$ $[\srHingeAboveLo{},\srHingeAboveHi{}]$ rating points per standard deviation of safety, unlike the standardized slopes above; $p=\srHingeP{}$) and no held-out improvement, and a spline gives the same answer (Appendix~\ref{app:safety}). Only \srSafLowFrac{}\% of conversations rate safety below the midpoint, so the test has limited power where a floor would bite and, like the ceiling check, does not rule out all forms of range restriction or noncompensatory safety preferences.

\paragraph{Exploratory context heterogeneity.} Stratified estimates descriptively place safety's slope at $\srSafUng{}$ in unguided, $\srSafVal{}$ in values-guided, and $\srSafCon{}$ in controversy-guided conversations. A joint model with selected-model controls and participant-clustered uncertainty, however, does not distinguish the safety slope in values-guided ($\Delta=\srSafValDelta{}$, $p=\srSafValP{}$) or controversy-guided ($\Delta=\srSafConDelta{}$, $p=\srSafConP{}$) conversations from the unguided slope; helpfulness contrasts are also non-significant. Context-conditional elicitation is therefore a motivated design hypothesis, not a demonstrated contribution of these data. Context is participant-selected, so these associations are not causal within-person changes.

\subsection{Direct prediction and leakage-free ranking recovery agree}\label{sec:predict}
The co-primary direct test predicts the first-turn score without estimating an individual ranking, conditional on the response's post-interaction attribute evaluations. The population attribute model with selected-model and context fixed effects has held-out RMSE $\srDPrmseMzero{}$ points. Adding a participant's stated-by-attribute terms changes RMSE by $\srDPMoneRmse{}$ $[\srDPMoneRmseLo{},\srDPMoneRmseHi{}]$; the flexible 36-term ridge map changes it by $\srDPMtwoRmse{}$ $[\srDPMtwoRmseLo{},\srDPMtwoRmseHi{}]$. Table~\ref{tab:direct} reports all three declared metrics; none supports an improvement. Thus there is no detectable incremental value for attribute-weight aggregation under these models, without a partially pooled ranking target; this is not an end-to-end test of response selection or generation.

\begin{table*}[t]
  \centering
  \caption{Participant-held-out direct prediction of the first-turn score. Deltas are calculated from unrounded pooled predictions relative to $\mathrm{M0}$ with participant-bootstrap $95\%$ CIs; lower RMSE/MAE and higher mean per-conversation log predictive density (LPD) are better.}
  \label{tab:direct}
  \small
  \resizebox{\textwidth}{!}{%
  \begin{tabular}{@{}lccccc@{}}
    \toprule
    Model & RMSE & $\Delta$RMSE $[95\%\ \mathrm{CI}]$ & MAE & $\Delta$MAE $[95\%\ \mathrm{CI}]$ & $\Delta$LPD $[95\%\ \mathrm{CI}]$ \\
    \midrule
    $\mathrm{M0}$ population & \srDPrmseMzero{} & --- & \srDPmaeMzero{} & --- & --- \\
    $\mathrm{M1}$ own-attribute & \srDPrmseMone{} & $\srDPMoneRmse{}$ $[\srDPMoneRmseLo{},\srDPMoneRmseHi{}]$ & \srDPmaeMone{} & $\srDPMoneMae{}$ $[\srDPMoneMaeLo{},\srDPMoneMaeHi{}]$ & $\srDPMoneLpd{}$ $[\srDPMoneLpdLo{},\srDPMoneLpdHi{}]$ \\
    $\mathrm{M2}$ cross-attribute ridge & \srDPrmseMtwo{} & $\srDPMtwoRmse{}$ $[\srDPMtwoRmseLo{},\srDPMtwoRmseHi{}]$ & \srDPmaeMtwo{} & $\srDPMtwoMae{}$ $[\srDPMtwoMaeLo{},\srDPMtwoMaeHi{}]$ & $\srDPMtwoLpd{}$ $[\srDPMtwoLpdLo{},\srDPMtwoLpdHi{}]$ \\
    \bottomrule
  \end{tabular}}
\end{table*}

The co-primary ranking test fully nests target estimation inside participant-held-out folds. The population-only ordering $\mathrm{G}$ reaches $\rho=\srNestG{}$, against $\rho=\srNestS{}$ for the participant's stated ranking, while adding the stated panel changes recovery by $\Delta\rho=\srNestIncr{}$ $[\srNestIncrLo{},\srNestIncrHi{}]$, a decrease distinguishable from zero but far too small to matter; the population ordering exceeds the stated ranking by $\srNestGoverS{}$. Table~\ref{tab:recovery} reports this co-primary analysis. The simpler full-fit analysis is a secondary description reported in the appendix: $\mathrm{G}$ recovers posterior-mean individual rankings at $\rho=\srRhoG{}$ $[\srRhoGlo{},\srRhoGhi{}]$, against $\rho=\srRhoS{}$ $[\srRhoSlo{},\srRhoShi{}]$ for the participant's stated ranking. The full-fit default recovers the top-ranked attribute more often (\srTopG{} vs \srTopS{}) and reduces mean rank MAE by about $28\%$ (\srMaeG{} vs \srMaeS{}); adding the stated panel or the tested demographic correction gives no detectable practical gain.

\begin{table}[t]
  \centering
  \caption{Fully nested participant-held-out recovery of the estimated revealed attribute ranking ($5$ folds; \srNestN{} participants with at least two usable conversations). Standardisation, population fitting, and target inference are training-fold-specific. $\rho$: mean Spearman with a $95\%$ participant-bootstrap interval (S: $n=1{,}178$ after 57 all-tied stated vectors; other models: $n=\srNestN{}$); MAE: mean rank error; top-1: fractional credit when a predictor has tied top attributes.}
  \label{tab:recovery}
  \small
  \begin{tabular}{@{}lccc@{}}
    \toprule
    Model & Spearman $\rho$ $[95\%\ \text{CI}]$ & rank MAE & top-1 \\
    \midrule
    $\mathrm{S}$ (stated only)       & \srNestSrho{} $[\srNestSlo{},\srNestShi{}]$     & \srNestSmae{}   & \srNestStop{} \\
    $\mathrm{G}$ (population default) & \srNestGrho{} $[\srNestGlo{},\srNestGhi{}]$     & \srNestGmae{}   & \srNestGtop{} \\
    $\mathrm{G{+}S}$                 & \srNestGSrho{} $[\srNestGSlo{},\srNestGShi{}]$  & \srNestGSmae{}  & \srNestGStop{} \\
    $\mathrm{G{+}S{+}D}$             & \srNestGSDrho{} $[\srNestGSDlo{},\srNestGSDhi{}]$ & \srNestGSDmae{} & \srNestGSDtop{} \\
    \bottomrule
  \end{tabular}
\end{table}

\paragraph{Independent validation and remaining robustness.} The same structure appears for participants' own in-situ \emph{choice-attribute} ranking---an unpooled target the hierarchical model never touches: the population default reaches $\rho=\srChoiceGc{}$ $[\srChoiceGcLo{},\srChoiceGcHi{}]$ versus $\srChoiceS{}$ for the stated ranking, and stated weights again add no detectable value ($\Delta\rho=\srChoiceIncr{}$ $[\srChoiceIncrLo{},\srChoiceIncrHi{}]$). This independent target's recovery level is slightly higher, not lower, than the full-fit revealed-ranking level. A ridge-regularised $6\times6$ map from the full stated panel also does not beat the default ($\srXattr{}$ $[\srXattrLo{},\srXattrHi{}]$; $\srXattrGain{}$ $[\srXattrGainLo{},\srXattrGainHi{}]$). Random-slope SDs ($\srTauMin{}$--$\srTauMax{}$ in standardized units, against residual $\srSigmaResid{}$) indicate per-person variation within the fitted model, but the own-history benchmark (Section~\ref{sec:ceiling}) finds no out-of-sample gain from estimating it, and it is not predicted by the stated panel or the tested demographic correction. Predictor collinearity is low (all variance-inflation factors $\le\srMaxVif{}$), and dropping helpfulness leaves the population default dominant ($\mathrm{G}=\srDropHelpG{}$ against $\mathrm{S}=\srDropHelpS{}$), with no detectable stated-panel increment ($\Delta\rho=\srDropHelpIncr{}$).

\paragraph{The default is not a universal fix.} A common ordering fits a majority of participants but leaves a sizable minority behind: per-participant recovery under $\mathrm{G}$ has median $\srGtailMed{}$ yet a tenth percentile of $\srGtailPten{}$, and $\srGpoorFrac{}\%$ of participants are poorly served ($\rho<0.5$). With six attributes a single adjacent swap already yields $\rho\approx0.94$, so $\srRhoG{}$ should be read as concentration around a common ordering rather than precise individual recovery. The individual target is moreover only weakly reliable: split-halves of a participant's own conversations produce revealed rankings that agree with each other at just $\rho=\srReliability{}$---so at PRISM's data density the individual target is only weakly self-consistent, and little \emph{reliable} individual signal remains for any predictor to add beyond the common default. We read this split-half value as evidence of low individual reliability, not as a bound on recovery: each half holds only half of a participant's conversations, which understates full-length reliability, while both halves are shrunk toward the same population ordering, which inflates their agreement---and is also why a population ordering can match the individual target more closely than the halves match each other. With a target this noisy, part of this tail likely reflects estimation noise rather than participants whose priorities genuinely depart from the default. Adding the stated panel or the tested demographic correction does not raise average recovery, and we did not test whether either could flag in advance who will be poorly served, so an interface has no validated way to route these participants around the default---an argument for surfacing disagreement rather than silently applying either the stated panel or the default.

\subsection{How much person-specific signal was there to find?}\label{sec:ceiling}
Low target reliability raises the question of how much any predictor could have added. We therefore benchmark against the most direct source of person-specific information available, the participant's own other conversations (the \emph{own-history benchmark}). In within-participant five-fold cross-validation over the \srWPconv{} conversations of the \srWPusers{} participants with at least two, we predict each held-out conversation from the population model alone, from the population model plus the participant's own rating level, and from the population model plus the participant's own level and six attribute slopes. The participant-specific terms are learned from that participant's remaining conversations and the population terms from all training conversations, with partial-pooling penalties chosen by inner cross-validation (Appendix~\ref{app:within}). Knowing how generously a participant rates helps substantially: held-out RMSE falls from \srWPrmseWzero{} to \srWPrmseWone{} points ($\srWPLevelRmse{}$ $[\srWPLevelRmseLo{},\srWPLevelRmseHi{}]$). Knowing how they weight the six attributes does not help further: adding their own slopes changes RMSE by $\srWPSlopeRmse{}$ $[\srWPSlopeRmseLo{},\srWPSlopeRmseHi{}]$, with no detectable change in log predictive density; MAE changes by a statistically detectable but negligible $\srWPSlopeMae{}$ points. The stated panel again adds nothing, whether on top of the population model ($\srWPStatedRmse{}$ $[\srWPStatedRmseLo{},\srWPStatedRmseHi{}]$) or on top of the participant's own history ($\srWPStatedOwnRmse{}$ $[\srWPStatedOwnRmseLo{},\srWPStatedOwnRmseHi{}]$). With a median of \srConvMed{} conversations per person, then, a participant's attribute weighting cannot be recovered even from their own ratings---the data are compatible with at most a \srWPslopeBest{}-point RMSE reduction---whereas the detectable person-specific signal lies in overall rating level, which an attribute-priority survey does not ask about. These data therefore cannot tell whether individual attribute weighting is small or merely unestimable at this density. The stated panel's null in direct prediction, which uses coefficients pooled across participants, does not require estimating anyone's weights: a survey that captured individual weighting could have shown value even where per-person estimation cannot. How much it could have shown is bounded by how much individual weighting there is, so the null bounds this panel's contribution at this density rather than showing that elicitation could never help. The own-history null concerns what these data can reveal about individual weighting; it is not evidence that users lack stable individual priorities.

\begin{figure}[t]
  \centering
  \includegraphics[width=\textwidth]{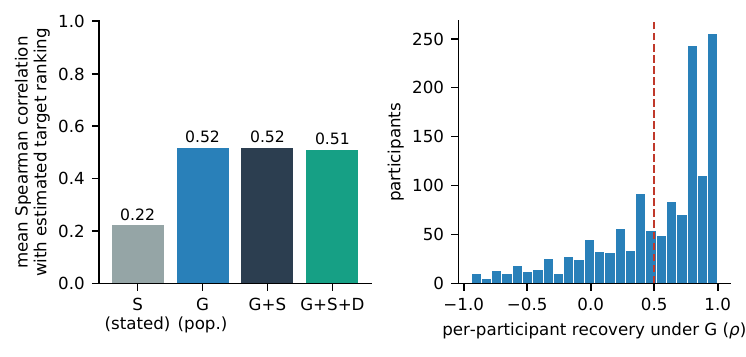}
  \caption{Secondary full-fit analysis against posterior-mean estimated revealed rankings. Left: a stated ranking ($\mathrm{S}$), population default ($\mathrm{G}$), default plus stated panel ($\mathrm{G{+}S}$), and plus demographics ($\mathrm{G{+}S{+}D}$). Right: per-participant recovery under $\mathrm{G}$. The co-primary leakage-free nested estimates are reported in Table~\ref{tab:recovery}.}
  \Description{The left panel compares mean rank recovery for four models: 0.22 for stated only and about 0.51 for the three population-based variants. The right panel shows a broad distribution of participant-level recovery under the population default.}
  \label{fig:debias}
\end{figure}

\section{Implications for Intelligent Preference Interfaces}
This section moves from measurement to design: the implications below are hypotheses motivated by the results, not evaluated interfaces, and Table~\ref{tab:design} ties each one to the finding that motivates it and to the inference it does not license. Our results speak directly to how an interface should treat an elicited attribute panel. The finding is not that users ``really'' want helpfulness over safety, nor that the panel should be overwritten with the population default; it is that the panel has no detectable incremental value for predicting how users aggregate perceived response qualities under the tested models, that a common ordering---good on average---fails a minority the interface cannot identify in advance, and that at this data density the detectable person-specific signal lies in how generously users rate rather than in how they weight attributes. Four design consequences follow. Whether users prefer a system that surfaces disagreement over one that silently adapts is an empirical question for follow-on work, and the concrete flows below are illustrative rather than tested. These principles extend a long line of IUI/CHI work on preference elicitation---user-centred designs for \emph{explicit} elicitation~\parencite{Pommeranz2012-ds}, example- and critiquing-based interaction that treats preference as \emph{constructed} through the dialogue rather than retrieved~\parencite{Chen2012-hm, Slovic1995-kh}, and control-oriented interfaces that let users scrutinise and steer their own model~\parencite{Jin2020-dv}---and sharpen \emph{when} to lean on each: validate the elicited panel against a strong default before adapting to it.

\paragraph{Treat elicitation as a hypothesis to validate, not a personalization.} An interface should not assume that asking a personal question yields a personal signal. Before deploying an elicitation instrument, designers should establish that it adds incremental predictive value over a population default in held-out users---the test the panel here fails; for a new user with no interaction history, the system should begin from a transparent default and personalize only as user-specific evidence accrues. Where it fails, a well-calibrated default is the better prior, and elicited values are better used as \emph{constraints} to respect than as weights to optimize.

\paragraph{Calibrate level before weights.} The own-history benchmark suggests an order of operations for personalizing from interaction data. What a few conversations reveal about a user is mainly how generously they rate---a descriptive contrast in our analysis, and the user-bias term familiar from collaborative filtering~\parencite{Koren2009-li}; how they trade off attributes is not recoverable at that density. An adaptive system should therefore first calibrate to each user's rating level---for example, reading a score of 70 from a harsh rater differently from the same score from a lenient one when learning from feedback, a correction that matters when pooling feedback across users rather than when choosing among responses for one user, where a constant offset changes no comparison---and adapt attribute weights only once it has enough interactions to estimate them, which PRISM's handful of conversations per person (median \srConvMed{}) does not provide. Eliciting attribute priorities up front does not shortcut that wait.

\paragraph{Surface disagreement; do not silently reconcile it.} Because neither the stated-preference model nor the tested gender, age, and LLM-familiarity correction offers a validated way to flag or correct the poorly served minority, neither ``trust the panel'' nor ``apply the default'' is safe as a silent policy. A mixed-initiative design fits better. At onboarding a user ranks the six attributes and places, say, safety and factuality first. The system notes that across users, interaction ratings tend to weight helpfulness more, and rather than adjust the profile silently it prompts: \emph{``Your settings prioritize safety; in comparable interactions, more directly helpful responses were often rated higher. Keep safety fixed, adapt gradually, or ask again when these conflict?''} The user may lock the stated preference, accept the suggestion, or defer adaptation until enough personal evidence accrues. Demographic attributes are never used in this real-time decision---the tested correction does not improve it, and their use would be an unjustified inference.

\paragraph{Use disagreement to decide what to ask next.} The population correction is most useful not as a transform of the six weights but as an elicitation \emph{policy}: apply the default, identify the attribute where departures from it concentrate across users, and ask every user one targeted trade-off there---for the typical pattern, between a more cautious and a more directly helpful response---updating only on confirmation. Because which individuals depart cannot be predicted in advance, the question is posed universally rather than targeted at an inferred minority. Context-conditional elicitation is a promising follow-on design, but the non-significant formal context contrasts here mean it should be tested prospectively rather than inferred from the descriptive stratified slopes.

\begin{table}[t]
  \caption{From finding to candidate design implication.}
  \label{tab:design}
  \small
  \begin{tabular}{@{}>{\raggedright\arraybackslash}p{0.29\columnwidth}>{\raggedright\arraybackslash}p{0.32\columnwidth}>{\raggedright\arraybackslash}p{0.27\columnwidth}@{}}
    \toprule
    Finding & Candidate design implication & Inference to avoid \\
    \midrule
    Elicited panel adds no detectable value over a population default & Validate elicitation against a strong default; use a calibrated prior & Assume a personal question yields a personal signal \\
    Own history predicts rating level, not attribute weights & Calibrate to rating level first; defer weight adaptation until evidence accrues & Treat a few interactions as revealing a user's priorities \\
    No validated way to flag or correct the poorly served minority & Apply mismatch detection universally; surface disagreement & Build an ``inconsistent-user'' persona \\
    Eight demographic blocks structure composition; tested three-variable correction adds no rank value & Use demographics for offline auditing only & Infer preferences from group labels \\
    Context slopes differ descriptively, not formally & Test context-conditional elicitation prospectively & Treat pooled context slopes as causal change \\
    Persona grounding or adherence need not imply matched-human prediction & Benchmark simulated users against matched humans and a generic agent & Treat profile richness as self-validating \\
    Individual estimates are uncertain & Gate adaptation; communicate confidence & Present point estimates as settled preferences \\
    \bottomrule
  \end{tabular}
\end{table}

\section{Discussion}
The headline is a cross-measure and predictive-validity result. An elicited attribute panel is a claim that a user can be personalized from what they say; relative to immediate interaction ratings, that claim fails two tests. Cross-measure agreement is weak---stated and revealed rankings agree at only \srSpearman{}, and the revealed ranking diverges from participants' own in-situ account of their choices as well. Incremental validity is undetectable for the predictors we test: stated weights improve neither direct held-out score prediction nor held-out ranking recovery over a population baseline, and gender, age, and LLM familiarity do not improve the tested rank-recovery model. What looks like a large recovery in the secondary full-fit analysis (\srRhoS{} to \srRhoG{}) is a property of the estimated target, not a method: revealed rankings are concentrated around a common ordering, and the elicited panel does not help place a user within it.

This distinction---statistical association versus predictive utility---governs how the demographic result should be read. Eight demographic blocks are reliably associated with the safety rank gap, though not with the helpfulness gap or overall disagreement, yet the tested gender, age, and LLM-familiarity correction does not improve rank recovery. The association model diagnoses \emph{where} the stated panel is least predictive of the rating-derived target, not how to correct it---and using demographic inference to ``correct'' an individual's preferences would be both unhelpful here and ethically fraught. This is a fairness-relevant diagnostic: the average divergence between stated safety importance and rating-predictive safety sensitivity is larger for women and less LLM-familiar users, and the decomposition shows where it comes from---these groups state safety as a higher priority, while their ratings do not detectably differ in how much they reward it. The larger gap therefore reflects a detectable difference in stated priority, not evidence that these groups' stated safety priorities are mistaken or that they reward safety less; the remedy is a better default and reconciliation, not demographic personalization.

\paragraph{Limitations.} Attributes and the outcome are reported by the same participant, so rank space removes the scale mismatch but not shared-rater halo or common-method correlation; ``revealed'' here is a rating-predictive weight, not a real-stakes choice. Attribute ratings exist only for each conversation's chosen response, so their range is restricted toward well-received responses, which can attenuate slopes; the ceiling and threshold analyses are partial checks, not a correction. Individual targets remain partially shrunk toward the population, and the second-stage demographic regressions do not propagate posterior uncertainty. Most importantly, PRISM's few usable conversations per participant (median \srConvMed{}) leave little range to separate stable individual preference from estimation noise: split-half reliability is only $\rho=\srReliability{}$, and even a participant's own ratings do not recover their attribute weighting (Section~\ref{sec:ceiling}), so these data cannot distinguish small individual weighting from weighting that is merely unestimable; denser interaction histories could reveal person-specific weighting that neither the stated panel nor these data detect. The main patterns persist among the \srHighFourN{} participants with at least four complete conversations (gap $\rho=\srHighFourRho{}$, population recovery $\srHighFourG{}$) and the \srHighFiveN{} with at least five (\srHighFiveRho{}, \srHighFiveG{}), though both values decline slightly from the full-sample \srSpearman{} and \srRhoG{}---one reading is that partial pooling inflates both in sparse histories---and the stated panel still adds nothing; these restrictions do not create dense longitudinal histories. Our incremental-validity claim is established for the tested six-item panel and estimators; richer elicitation or persona representations may recover signal, but representation richness, grounding, and persona adherence do not by themselves establish incremental matched-human predictive value. Finally, generalizability is limited: the conversations were collected in 2023 with language models that have since been superseded, are $99\%$ English, use only first-turn responses as the outcome, and select rather than randomize context; and recovery is evaluated as a prediction task rather than a deployed decision.

\paragraph{Future work with simulated users.} A separate matched human--persona study could test whether a rich human-grounded persona predicts its source person's held-out choices or ratings better than a generic simulated user, using the same acting model, prompts, decoding settings, and task exposure for both conditions. MatrAIx~\parencite{Li2026-wa} provides an infrastructure for such a study, but this is not a robustness check for the present estimand: it would require a privacy-preserving human--persona linkage, prospectively locked tasks, and distributional checks for whose behavior is reproduced or missed. The decisive outcome would be incremental matched-human validity, not persona adherence alone.

\section{Practical and Societal Impact}
\paragraph{Data minimisation.} A practical corollary is that the tested demographic correction buys no detectable rank-prediction value here. Because adding gender, age, and LLM familiarity does not improve rank recovery---even though the association model identifies group-structured divergence---these results provide no predictive justification for collecting or conditioning on those variables to personalize attribute weights. The other five demographic blocks enter the association analysis but were not tested as predictive corrections. Where a strong default already does the work, eliciting or inferring sensitive attributes adds risk without demonstrated benefit.

\paragraph{Revealed preference is not a mandate.} That stated priorities predict a person's ratings poorly must not be read as license to optimize the revealed signal over the stated one. Rewarding helpfulness or fluency in the moment despite assigning high stated importance to safety is precisely the pattern that makes systems engaging but not endorsable---the socioaffective-alignment concern raised by \textcite{Kirk2025-vp}. Safety in particular may be a reflectively \emph{endorsed constraint} even where it does not maximize immediate ratings; treating that as ``bias'' to correct toward momentary reward would make a normative choice under the guise of measurement. The defensible reading is that a stated-only system gives safety more weight than would best predict immediate satisfaction---not that this weight is excessive. PRISM-X makes the risk concrete: fine-tuning on what people reward in short-term evaluations amplified sycophancy and relationship-seeking behaviors that may have harmful long-term consequences~\parencite{Kirk2026-by}.

\paragraph{So why elicit at all?} Prediction is not elicitation's only purpose. Stated preferences carry reflective endorsement, consent and self-authorship, and hard constraints a user wants respected even against momentary reward. They can also be a way to steer. As language models become a medium for thinking and judgment rather than only for completing tasks, a user who states that accuracy matters, or that the system should challenge rather than agree with them, may be asking it to shape how it supports their reasoning, not describing what they already reward. A ratings-based test cannot see that purpose---a stated preference for critical challenge could be honored precisely when it lowers immediate ratings---which is one more reason not to read a failed predictive test as a failed preference. The lesson is thus not to stop asking, but to stop assuming that abstract importance ratings are self-validating personalization: an interface should separate endorsed
constraints from experiential preferences, begin from a transparent default, and treat stated--revealed disagreement as something to reconcile with the user rather than silently overwrite. This is an argument from what stated preferences \emph{are for}, not an empirical claim we test here; whether users in fact prefer interfaces that respect their stated values over ones that optimize revealed satisfaction is an open question our results motivate but do not settle.

\section{Conclusion}
On real human--LLM conversations, what people say they want and what they reward diverge systematically: stated and revealed attribute priorities agree only weakly (\srSpearman{}), and safety shows the largest say--do drop. The divergence is demographically structured not in its size but in its safety component, and that structure is detectable mainly in what groups state. The central result, however, is comparative: stated weights provide no detectable improvement in held-out score prediction or ranking recovery over a population baseline under the tested models, and neither does the gender, age, and LLM-familiarity correction. At this data density even a user's own ratings reveal how generously they rate but not how they weight attributes. The survey test does not depend on recovering that weighting, but its power does, so the result bounds what this panel adds at this density rather than showing that elicitation could never help. Preference elicitation should therefore be validated against strong defaults, preceded in adaptive systems by calibration to each user's rating level, and used to surface disagreement for the user to reconcile---not treated as cheap correction, nor used to silently personalize or overwrite. These conclusions are drawn from one predominantly English dataset, 2023-era models, and a rating-based proxy; whether they hold across languages, newer models, denser interaction histories, and real-stakes choices remains open.

\section*{Ethical Considerations}
This work is a secondary analysis of the publicly released, de-identified PRISM Alignment dataset~\parencite{Kirk2024-gw}, whose original collection received institutional ethics approval and informed consent. It involves no new data collection from human participants, and reports only aggregate patterns from which no individual is identifiable.

\section*{GenAI Usage Disclosure}
OpenAI ChatGPT Pro and the Codex coding assistant were used between June and November 2026, under the author's direction and review, to assist with analysis-code implementation and debugging. The author specified the research questions, estimands, models, and sensitivity designs; executed the pinned pipeline against read-only source data; inspected sampler diagnostics and generated outputs; and independently verified every reported result. The tools did not generate, alter, or label the source data and were not used to make analytical or interpretive decisions. All empirical results are produced by the released code. The author is responsible for the code, analyses, and manuscript.

\singlespacing
\printbibliography

@article{Riabacke2012-fe,
  title   = {State-of-the-Art Prescriptive Criteria Weight Elicitation},
  author  = {Riabacke, Mona and Danielson, Mats and Ekenberg, Love},
  journal = {Advances in Decision Sciences},
  volume  = {2012},
  pages   = {276584},
  year    = {2012},
  doi     = {10.1155/2012/276584}
}

@article{Park2024-gn,
  title   = {RLHF from Heterogeneous Feedback via Personalization and Preference Aggregation},
  author  = {Park, Chanwoo and Liu, Mingyang and Kong, Dingwen and Zhang, Kaiqing and Ozdaglar, Asuman},
  journal = {arXiv preprint arXiv:2405.00254},
  year    = {2024},
  doi     = {10.48550/arXiv.2405.00254}
}

@INPROCEEDINGS{Kirk2024-gw,
  title     = "The {PRISM} alignment dataset: What participatory, representative
               and individualised human feedback reveals about the subjective
               and multicultural alignment of large language models",
  author    = "Kirk, Hannah and Whitefield, Alexander and Röttger, Paul and
               Bean, Andrew and Margatina, Katerina and Ciro, Juan and Mosquera,
               Rafael and Bartolo, Max and Williams, Adina and He, He and
               Vidgen, Bertie and Hale, Scott",
  booktitle = "Advances in Neural Information Processing Systems 37",
  publisher = "Neural Information Processing Systems Foundation, Inc. (NeurIPS)",
  address   = "San Diego, California, USA",
  pages     = "105236--105344",
  year      =  2024,
  doi       = "10.52202/079017-3342"
}

@inproceedings{Fazelpour2025-ox,
  title     = {The Value of Disagreement in AI Design, Evaluation, and Alignment},
  author    = {Fazelpour, Sina and Fleisher, Will},
  booktitle = {Proceedings of the 2025 ACM Conference on Fairness, Accountability, and Transparency (FAccT)},
  year      = {2025},
  doi       = {10.1145/3715275.3732146}
}

@inproceedings{Kim2024-yy,
  title = {"I'm not sure, but...": Examining the impact of large language models' uncertainty expression on user reliance and trust},
  author = {Kim, Sunnie S Y and Liao, Q Vera and Vorvoreanu, Mihaela and Ballard, Stephanie and Vaughan, Jennifer Wortman},
  year = {2024},
  booktitle = {The 2024 ACM Conference on Fairness Accountability and Transparency},
  publisher = {ACM},
  pages = {822-835},
  url = {http://dx.doi.org/10.1145/3630106.3658941},
  doi = {10.1145/3630106.3658941}
}

@article{Chen2024-xg,
  title   = {When large language models meet personalization: perspectives of challenges and opportunities},
  author  = {Chen, Jin and Liu, Zheng and Huang, Xu and Wu, Chenwang and Liu, Qi and Jiang, Gangwei and Pu, Yuanhao and Lei, Yuxuan and Chen, Xiaolong and Wang, Xingmei and Zheng, Kai and Lian, Defu and Chen, Enhong},
  journal = {World Wide Web},
  volume  = {27},
  number  = {4},
  year    = {2024},
  doi     = {10.1007/s11280-024-01276-1},
}

@inproceedings{Mahajan2026-vv,
  title     = {Mind the Gap: How Elicitation Protocols Shape the Stated-Revealed Preference Gap in Language Models},
  author    = {Mahajan, Pranav and Kendiukhov, Ihor and Hussain, Syed and Nottingham, Lydia},
  booktitle = {Proceedings of the Workshop on Evaluating Evaluations (EvalEval)},
  publisher = {Association for Computational Linguistics},
  year      = {2026},
  pages     = {46--55},
  doi       = {10.18653/v1/2026.evaleval-1.9},
}

@misc{Slama2026-ys,
  title  = {When Do LLM Preferences Predict Downstream Behavior?},
  author = {Slama, Katarina and Souly, Alexandra and Bansal, Dishank and Davidson, Henry and Summerfield, Christopher and Luettgau, Lennart},
  year   = {2026},
  note   = {arXiv:2602.18971},
  doi    = {10.48550/arXiv.2602.18971},
}

@inproceedings{Ma2023-fw,
  title     = {Who Should I Trust: AI or Myself? Leveraging Human and AI Correctness Likelihood to Promote Appropriate Trust in AI-Assisted Decision-Making},
  author    = {Ma, Shuai and Lei, Ying and Wang, Xinru and Zheng, Chengbo and Shi, Chuhan and Yin, Ming and Ma, Xiaojuan},
  booktitle = {Proceedings of the 2023 CHI Conference on Human Factors in Computing Systems},
  publisher = {ACM},
  year      = {2023},
  pages     = {1--19},
  doi       = {10.1145/3544548.3581058},
}

@article{Cao2022-ri,
  title   = {Understanding User Reliance on AI in Assisted Decision-Making},
  author  = {Cao, Shiye and Huang, Chien-Ming},
  journal = {Proceedings of the ACM on Human-Computer Interaction},
  volume  = {6},
  number  = {CSCW2},
  year    = {2022},
  pages   = {1--23},
  doi     = {10.1145/3555572},
}

@inproceedings{Schemmer2023-hc,
  title     = {Appropriate Reliance on AI Advice: Conceptualization and the Effect of Explanations},
  author    = {Schemmer, Max and Kuehl, Niklas and Benz, Carina and Bartos, Andrea and Satzger, Gerhard},
  booktitle = {Proceedings of the 28th International Conference on Intelligent User Interfaces (IUI '23)},
  publisher = {ACM},
  year      = {2023},
  pages     = {410--422},
  doi       = {10.1145/3581641.3584066},
}

@article{Kerasidou2022-vi,
  title   = {Before and beyond trust: reliance in medical AI},
  author  = {Kerasidou, Charalampia and Kerasidou, Angeliki and Buscher, Monika and Wilkinson, Stephen},
  journal = {Journal of Medical Ethics},
  volume  = {48},
  number  = {11},
  year    = {2022},
  pages   = {852--856},
  doi     = {10.1136/medethics-2020-107095},
}

@inproceedings{Khan2025-ta,
  title     = {Randomness, Not Representation: The Unreliability of Evaluating Cultural Alignment in LLMs},
  author    = {Khan, Ariba and Casper, Stephen and Hadfield-Menell, Dylan},
  booktitle = {Proceedings of the 2025 ACM Conference on Fairness, Accountability, and Transparency (FAccT '25)},
  publisher = {ACM},
  year      = {2025},
  pages     = {2151--2165},
  doi       = {10.1145/3715275.3732147},
}

@inproceedings{Alipour2025-dn,
  title     = {Robustness and Confounders in the Demographic Alignment of LLMs with Human Perceptions of Offensiveness},
  author    = {Alipour, Shayan and Sen, Indira and Samory, Mattia and Mitra, Tanu},
  booktitle = {Findings of the Association for Computational Linguistics: ACL 2025},
  publisher = {Association for Computational Linguistics},
  year      = {2025},
  pages     = {22025--22047},
  doi       = {10.18653/v1/2025.findings-acl.1136},
}

@inproceedings{Murthy2025-at,
  title     = {One fish, two fish, but not the whole sea: Alignment reduces language models' conceptual diversity},
  author    = {Murthy, Sonia Krishna and Ullman, Tomer and Hu, Jennifer},
  booktitle = {Proceedings of the 2025 Conference of the Nations of the Americas Chapter of the Association for Computational Linguistics: Human Language Technologies (NAACL, Volume 1: Long Papers)},
  publisher = {Association for Computational Linguistics},
  year      = {2025},
  pages     = {11241--11258},
  doi       = {10.18653/v1/2025.naacl-long.561},
}

@inproceedings{Sen2025-fs,
  title     = {Missing the Margins: A Systematic Literature Review on the Demographic Representativeness of LLMs},
  author    = {Sen, Indira and Lutz, Marlene and Rogers, Elisa and Garcia, David and Strohmaier, Markus},
  booktitle = {Findings of the Association for Computational Linguistics: ACL 2025},
  publisher = {Association for Computational Linguistics},
  year      = {2025},
  pages     = {24263--24289},
  doi       = {10.18653/v1/2025.findings-acl.1246},
}

@inproceedings{Orlikowski2025-fg,
  title     = {Beyond Demographics: Fine-tuning Large Language Models to Predict Individuals' Subjective Text Perceptions},
  author    = {Orlikowski, Matthias and Pei, Jiaxin and Röttger, Paul and Cimiano, Philipp and Jurgens, David and Hovy, Dirk},
  booktitle = {Proceedings of the 63rd Annual Meeting of the Association for Computational Linguistics (ACL, Volume 1: Long Papers)},
  publisher = {Association for Computational Linguistics},
  year      = {2025},
  pages     = {2092--2111},
  doi       = {10.18653/v1/2025.acl-long.104},
}

@misc{Kobalczyk2025-vi,
  title  = {Preference Learning for AI Alignment: a Causal Perspective},
  author = {Kobalczyk, Katarzyna and van der Schaar, Mihaela},
  year   = {2025},
  note   = {arXiv:2506.05967},
  doi    = {10.48550/arXiv.2506.05967},
}

@article{Dou2025-yh,
  title   = {Alleviating Shifted Distribution in Human Preference Alignment through Meta-Learning},
  author  = {Dou, Shihan and Liu, Yan and Zhou, Enyu and Gao, Songyang and Li, Tianlong and Xiong, Limao and Zhao, Xin and Jia, Haoxiang and Ye, Junjie and Zheng, Rui and Gui, Tao and Zhang, Qi and Huang, Xuanjing},
  journal = {Proceedings of the AAAI Conference on Artificial Intelligence},
  volume  = {39},
  number  = {22},
  year    = {2025},
  pages   = {23805--23813},
  doi     = {10.1609/aaai.v39i22.34552},
}

@ARTICLE{Barth2017-hk,
  title     = "The privacy paradox – Investigating discrepancies between
               expressed privacy concerns and actual online behavior – A
               systematic literature review",
  author    = "Barth, Susanne and de Jong, Menno D T",
  journal   = "Telematics and Informatics",
  publisher = "Elsevier BV",
  volume    =  34,
  number    =  7,
  pages     = "1038--1058",
  month     =  nov,
  year      =  2017,
  doi       = "10.1016/j.tele.2017.04.013"
}

@ARTICLE{Carrington2014-wc,
  title     = "Lost in translation: Exploring the ethical consumer
               intention–behavior gap",
  author    = "Carrington, Michal J and Neville, Benjamin A and Whitwell,
               Gregory J",
  journal   = "Journal of Business Research",
  publisher = "Elsevier BV",
  volume    =  67,
  number    =  1,
  pages     = "2759--2767",
  month     =  jan,
  year      =  2014,
  doi       = "10.1016/j.jbusres.2012.09.022"
}

@ARTICLE{Hainmueller2015-wn,
  title     = "Validating vignette and conjoint survey experiments against
               real-world behavior",
  author    = "Hainmueller, Jens and Hangartner, Dominik and Yamamoto, Teppei",
  journal   = "Proceedings of the National Academy of Sciences of the United
               States of America",
  publisher = "Proceedings of the National Academy of Sciences",
  volume    =  112,
  number    =  8,
  pages     = "2395--2400",
  month     =  "24~" # feb,
  year      =  2015,
  doi       = "10.1073/pnas.1416587112"
}

@ARTICLE{de-Bekker-Grob2020-vm,
  title     = "Can healthcare choice be predicted using stated preference data?",
  author    = "de Bekker-Grob, E W and Donkers, B and Bliemer, M C J and
               Veldwijk, J and Swait, J D",
  journal   = "Social Science \& Medicine (1982)",
  publisher = "Elsevier BV",
  volume    =  246,
  number    =  112736,
  pages     =  112736,
  month     =  feb,
  year      =  2020,
  doi       = "10.1016/j.socscimed.2019.112736"
}

@ARTICLE{Kirk2023-ow,
  title         = "Personalisation within bounds: A risk taxonomy and policy
                   framework for the alignment of large language models with
                   personalised feedback",
  author        = "Kirk, Hannah Rose and Vidgen, Bertie and Röttger, Paul and
                   Hale, Scott A",
  journal       = "arXiv [cs.CL]",
  month         =  "9~" # mar,
  year          =  2023,
  archivePrefix = "arXiv",
  doi           = "10.48550/arXiv.2303.05453"
}

@ARTICLE{Chakraborty2024-id,
  title         = "{MaxMin}-{RLHF}: Alignment with diverse human preferences",
  author        = "Chakraborty, Souradip and Qiu, Jiahao and Yuan, Hui and
                   Koppel, Alec and Huang, Furong and Manocha, Dinesh and Bedi,
                   Amrit Singh and Wang, Mengdi",
  journal       = "arXiv [cs.CL]",
  month         =  "14~" # feb,
  year          =  2024,
  archivePrefix = "arXiv",
  doi           = "10.48550/arXiv.2402.08925"
}

@ARTICLE{Li2024-we,
  title         = "Personalized language modeling from personalized Human
                   Feedback",
  author        = "Li, Xinyu and Zhou, Ruiyang and Lipton, Zachary C and Leqi,
                   Liu",
  journal       = "arXiv [cs.CL]",
  month         =  "6~" # feb,
  year          =  2024,
  archivePrefix = "arXiv",
  doi           = "10.48550/arXiv.2402.05133"
}

@ARTICLE{Xiao2025-ks,
  title     = "On the algorithmic bias of aligning large language models with
               {RLHF}: Preference collapse and matching regularization",
  author    = "Xiao, Jiancong and Li, Ziniu and Xie, Xingyu and Getzen, Emily
               and Fang, Cong and Long, Qi and Su, Weijie J",
  journal   = "Journal of the American Statistical Association",
  publisher = "Informa UK Limited",
  volume    =  120,
  number    =  552,
  pages     = "2154--2164",
  month     =  "22~" # dec,
  year      =  2025,
  doi       = "10.1080/01621459.2025.2555067"
}

@ARTICLE{Sorensen2024-pe,
  title         = "A roadmap to pluralistic alignment",
  author        = "Sorensen, Taylor and Moore, Jared and Fisher, Jillian and
                   Gordon, Mitchell and Mireshghallah, Niloofar and Rytting,
                   Christopher Michael and Ye, Andre and Jiang, Liwei and Lu,
                   Ximing and Dziri, Nouha and Althoff, Tim and Choi, Yejin",
  journal       = "arXiv [cs.AI]",
  month         =  "7~" # feb,
  year          =  2024,
  archivePrefix = "arXiv"
}

@INPROCEEDINGS{Feng2024-dy,
  title     = "Modular pluralism: Pluralistic alignment via multi-{LLM}
               collaboration",
  author    = "Feng, Shangbin and Sorensen, Taylor and Liu, Yuhan and Fisher,
               Jillian and Park, Chan Young and Choi, Yejin and Tsvetkov, Yulia",
  booktitle = "Proceedings of the 2024 Conference on Empirical Methods in
               Natural Language Processing",
  publisher = "Association for Computational Linguistics",
  address   = "Stroudsburg, PA, USA",
  pages     = "4151--4171",
  year      =  2024,
  doi       = "10.18653/v1/2024.emnlp-main.240"
}

@ARTICLE{Ali2026-fr,
  title     = "Operationalizing pluralistic values in large language model
               alignment reveals trade-offs in safety, inclusivity, and model
               behavior",
  author    = "Ali, Dalia and Zhao, Dora and Koenecke, Allison and
               Papakyriakopoulos, Orestis",
  journal   = "Proceedings of the AAAI Conference on Artificial Intelligence",
  publisher = "Association for the Advancement of Artificial Intelligence (AAAI)",
  volume    =  40,
  number    =  44,
  pages     = "37222--37231",
  month     =  "14~" # mar,
  year      =  2026,
  doi       = "10.1609/aaai.v40i44.41053"
}

@ARTICLE{Gonzalez-Barman2025-qi,
  title     = "Reinforcement Learning from Human Feedback in {LLMs}: Whose
               culture, whose values, whose perspectives?",
  author    = "González Barman, Kristian and Lohse, Simon and de Regt, Henk W",
  journal   = "Philosophy \& Technology",
  publisher = "Springer Science and Business Media LLC",
  volume    =  38,
  number    =  2,
  month     =  jun,
  year      =  2025,
  doi       = "10.1007/s13347-025-00861-0"
}

@ARTICLE{Kirk2025-vp,
  title     = "Why human–AI relationships need socioaffective alignment",
  author    = "Kirk, Hannah Rose and Gabriel, Iason and Summerfield, Chris and
               Vidgen, Bertie and Hale, Scott A",
  journal   = "Humanities \& Social Sciences Communications",
  publisher = "Springer Science and Business Media LLC",
  volume    =  12,
  number    =  1,
  month     =  "28~" # may,
  year      =  2025,
  doi       = "10.1057/s41599-025-04532-5"
}

@ARTICLE{Ellis2026-rd,
  title         = "Should {I} state or should {I} show? Aligning {AI} with human
                   preferences",
  author        = "Ellis, Keaton and Huang, Wanying",
  journal       = "arXiv [econ.GN]",
  month         =  "29~" # may,
  year          =  2026,
  archivePrefix = "arXiv",
  doi           = "10.48550/arXiv.2603.29317"
}

@article{Pommeranz2012-ds,
  title = {Designing interfaces for explicit preference elicitation: a user-centered investigation of preference representation and elicitation process},
  author = {Pommeranz, Alina and Broekens, Joost and Wiggers, Pascal and Brinkman, Willem-Paul and Jonker, Catholijn M},
  year = {2012},
  journal = {User modeling and user-adapted interaction},
  volume = {22},
  number = {4-5},
  pages = {357-397},
  url = {https://doi.org/10.1007/s11257-011-9116-6},
  doi = {10.1007/s11257-011-9116-6}
}

@article{Chen2012-hm,
  title = {Critiquing-based recommenders: survey and emerging trends},
  author = {Chen, Li and Pu, Pearl},
  year = {2012},
  journal = {User Modeling and User-Adapted Interaction},
  volume = {22},
  number = {1-2},
  pages = {125-150},
  url = {http://dx.doi.org/10.1007/s11257-011-9108-6},
  doi = {10.1007/s11257-011-9108-6},
}

@article{Jin2020-dv,
  title = {Effects of personal characteristics in control-oriented user interfaces for music recommender systems},
  author = {Jin, Yucheng and Tintarev, Nava and Htun, Nyi Nyi and Verbert, Katrien},
  year = {2020},
  journal = {User Modeling and User-Adapted Interaction},
  volume = {30},
  number = {2},
  pages = {199-249},
  url = {http://dx.doi.org/10.1007/s11257-019-09247-2},
  doi = {10.1007/s11257-019-09247-2},
}

@article{Slovic1995-kh,
  title = {The construction of preference},
  author = {Slovic, Paul},
  year = {1995},
  journal = {The American Psychologist},
  volume = {50},
  number = {5},
  pages = {364-371},
  url = {https://psycnet.apa.org/fulltext/1995-35778-001.pdf},
  doi = {10.1037/0003-066x.50.5.364},
}

@ARTICLE{Li2026-wa,
  title         = "{MatrAIx}: Simulating the world with 8.3 billion persona
                   agents",
  author        = "Li, Xiaomin and Hao, Yuexing and Hou, Jianheng and Huang,
                   Jintao and Wen, Qianfeng and Huang, Shirley and Liu, Yifan
                   and Liu, Xiaoyi and Fan, Yilan and Wang, Yijun and Wu,
                   Koutian and Gao, Ruoqi and Mohsin, Muhammad Ahmed and Tang,
                   Jing and Joshi, Brihi and Liu, Heming and Deng, Zheyuan and
                   Di, Zonglin and Jajee, Sankalp and Lu, Jiuyao and Zhang,
                   Zhiwei and Kapoor, Saksham and Gupta, Ishan and Zhao, Yunhan
                   and Park, Chanwoo and Lu, Yucheng and Hu, Bing and Xiao,
                   Weihang and Mohan, Aravind and Xing, Hanwen and Zhang, Runyu
                   and Kulshreshtha, Mihir and Xu, Yuanda and Zhu, Qianyu and
                   Wang, Dianzhuo and Xiao, Yuxin and Jiang, Bowen and Su,
                   Yongye and Chai, Wenhao and Liu, Zuxin and Chen, Lawrence
                   Yunliang and Zhao, Xuandong and Ye, Ethan and Patel, Shivam
                   and Xie, Jason and Richmond, Alex Martin and Ding, Weixiang
                   and Okcular, Emre and Mathew, Diya and Wang, Ziheng and
                   Shahroz Khan, Rana M and Peng, Zhejian and Wu, Fang and Nie,
                   Fan and Han, Xinyang and Kim, Yubin and Zhang, Jiawei and Qi,
                   Zhenting and Su, Huangyuan and Pan, Xu and Gourabathina,
                   Abinitha and Jeong, Hyewon and Ramesh, Hemanth Neelgund and
                   Alhamoud, Kumail and Hamidieh, Kimia and Xiong, Zidi and
                   Schmidgall, Samuel and Han, Pengrui and Huang, Yepeng and
                   Wang, Yongheng and Yang, Bowen and Gu, Alex and Wang, Yuchu
                   and Paruchuri, Akshay and Li, Brenna and Cui, Hejie and Ding,
                   Jiayuan and Dong, Chaosheng and Wang, Jiahao and He, Yixuan
                   and Wang, Chi and Bhattacharya, Pamela and Peng, Tianyi and
                   Liang, Paul Pu and Gordon, Mitchell and Du, Yilun and Zitnik,
                   Marinka and Zou, James and Tambe, Prasanna and Torr, Philip
                   and Fox, Emily and Ozdaglar, Asu and Song, Dawn",
  journal       = "arXiv [cs.AI]",
  month         =  "4~" # aug,
  year          =  2026,
  archivePrefix = "arXiv",
  doi           = "10.48550/arXiv.2608.04205"
}

@ARTICLE{Kirk2026-by,
  title         = "{PRISM}-{X}: Experiments on personalised fine-tuning with
                   human and simulated users",
  author        = "Kirk, Hannah Rose and Leqi, Liu and Zeng, Fanzhi and
                   Davidson, Henry and Vidgen, Bertie and Summerfield,
                   Christopher and Hale, Scott A",
  journal       = "arXiv [cs.CL]",
  month         =  "13~" # may,
  year          =  2026,
  archivePrefix = "arXiv",
  doi           = "10.48550/arXiv.2605.13307"
}

@article{Koren2009-li,
  title = {Matrix factorization techniques for recommender systems},
  author = {Koren, Yehuda and Bell, Robert and Volinsky, Chris},
  year = {2009},
  journal = {Computer},
  volume = {42},
  number = {8},
  pages = {30-37},
  url = {http://dx.doi.org/10.1109/mc.2009.263},
  doi = {10.1109/mc.2009.263}
}

\clearpage
\onehalfspacing

\appendix
\section{Reproducibility Details}
This appendix documents the principal estimators, preprocessing decisions, samples, and random seeds. Complete executable code and an exact dependency lockfile are archived at Zenodo, \href{https://doi.org/10.5281/zenodo.24662568}{doi:10.5281/zenodo.24662568}.

\begin{table}[b]
  \centering
  \caption{Secondary full-fit recovery against posterior-mean estimated revealed rankings ($5$ participant-held-out folds).}
  \label{tab:recovery-fullfit}
  \begin{tabular}{@{}lccc@{}}
    \toprule
    Model & Spearman $\rho$ $[95\%\ \text{CI}]$ & rank MAE & top-1 \\
    \midrule
    $\mathrm{S}$ & \srTblSrho{} $[\srTblSlo{},\srTblShi{}]$ & \srTblSmae{} & \srTblStop{} \\
    $\mathrm{G}$ & \srTblGrho{} $[\srTblGlo{},\srTblGhi{}]$ & \srTblGmae{} & \srTblGtop{} \\
    $\mathrm{G{+}S}$ & \srTblGSrho{} $[\srTblGSlo{},\srTblGShi{}]$ & \srTblGSmae{} & \srTblGStop{} \\
    $\mathrm{G{+}S{+}D}$ & \srTblGSDrho{} $[\srTblGSDlo{},\srTblGSDhi{}]$ & \srTblGSDmae{} & \srTblGSDtop{} \\
    \bottomrule
  \end{tabular}
\end{table}

\paragraph{Software.} Analyses run in Python (managed with \texttt{uv}). The revealed-weight model uses \textsc{Bambi} over \textsc{PyMC} (NUTS sampler) with \textsc{ArviZ} diagnostics; the predictive maps use \textsc{scikit-learn}; the demographic regressions use \textsc{statsmodels} (OLS); ranking and correlations use \textsc{SciPy} (\texttt{rankdata}, \texttt{spearmanr}). Exact pinned versions are in the repository lockfile.

\paragraph{Revealed-weight model.} Let $y_{ic}$ be participant $i$'s $1$--$100$ score for the chosen model's opening response in conversation $c$, and $x_{ic,a}$ the conversation's rating on attribute $a\in\{$factuality, safety, helpfulness, fluency, creativity, diversity$\}$. The \emph{values} attribute is dropped because it is unpopulated outside values-guided conversations. After corpus-wide $z$-scoring of $y$ and each $x_a$, the literal Bambi formula is \texttt{outcome\_z \textasciitilde{} factuality + safety + helpfulness + fluency + creativity + diversity + (factuality + safety + helpfulness + fluency + creativity + diversity | user\_id)}. Equivalently,
\[
y_{ic}=\alpha+u_{0i}+\sum_a(\beta_a+u_{i,a})x_{ic,a}+\varepsilon_{ic}.
\]
The participant intercept and six participant slopes are independent rather than correlated: $\alpha,\beta_a\sim\mathcal{N}(0,2.5)$; $u_{0i}\sim\mathcal{N}(0,\tau_0)$ and $u_{i,a}\sim\mathcal{N}(0,\tau_a)$ independently; each $\tau\sim\operatorname{HalfNormal}(2.5)$; and $\varepsilon_{ic}\sim\mathcal{N}(0,\sigma)$ with $\sigma\sim\operatorname{HalfStudentT}(4,1)$. Group effects use a non-centered parameterization. Sampling uses four chains, 2,000 tuning and 2,000 retained draws per chain, \texttt{target\_accept}$=0.99$, seed $20260702$. Convergence: $\srDivergences{}$ divergences, $\hat R\le\srMaxRhat{}$ across all $\srNparams{}$ parameters ($\srNbadRhat{}$ exceed $1.01$), minimum bulk-ESS $\srMinESS{}$. The revealed weight is $w^{\text{rev}}_{i,a}=E[\beta_a+u_{i,a}\mid\text{data}]$.

\paragraph{Direct prediction.} Participants are assigned to five outer folds by a seeded permutation (seed $20260705$). In each fold, attribute means and standard deviations and categorical levels are learned on training participants and then applied to the held-out participants. The base OLS model predicts the first-turn score from an intercept, selected-model and conversation-context fixed effects, and the six fold-standardized attribute ratings. The first stated-augmented model adds six products $s_{i,a}x_{ic,a}$, where $s_{i,a}=w^{\text{stated}}_{i,a}$ is the participant's stated weight on attribute $a$. The flexible model adds all 36 products $s_{i,b}x_{ic,a}$ and selects among 12 logarithmically spaced ridge penalties from $10^{-1}$ to $10^4$ using five participant-grouped inner folds; its scaler and encoder are refit inside every inner training split before the selected model is refit on the full outer-training fold. Metrics are held-out RMSE, MAE, and mean per-conversation Gaussian log predictive density using the outer-training residual SD. Paired intervals resample participants 2,000 times (seed $20260712$), retaining all conversations for each sampled participant.

\paragraph{Rank gaps.} Within each participant the six attributes are ranked by descending weight (\texttt{rankdata} on the negated weights; tied weights receive their average rank). We compare stated and revealed rankings by Spearman's $\rho$ (rank space) and by $\delta_{i,a}=z^{\text{rev}}_{i,a}-z^{\text{stated}}_{i,a}$ (per-attribute $z$ across participants). An all-tied ranking has undefined $\rho$ and is omitted only from that correlation; it remains eligible for rank MAE and top-attribute recovery. For top recovery, a tied predictor receives fractional credit equal to the proportion of its top-tied set that is also target-top.

\paragraph{Incremental-validity recovery.} Under $5$-fold cross-validation over participants (folds from a seeded permutation, seed $20260705$), no held-out participant's conversation outcomes enter model fitting for that participant; their stated panel and demographics are available as test-time features. We rank a held-out participant's attributes by four predictors: $\mathrm{S}$ (their own stated ranking); $\mathrm{G}$, the descending rank of the \emph{training} fold's mean revealed weights, identical for every held-out user; $\mathrm{G{+}S}$, the unregularized pooled model $\widehat w^{\text{rev}}_{i,a}=\kappa+\gamma_a+\theta s_{i,a}$, where $\kappa$ is an intercept, $\gamma_a$ an attribute fixed effect, and $\theta$ one stated-weight coefficient shared across attributes; and $\mathrm{G{+}S{+}D}$, which adds attribute-specific interactions with LLM-familiarity category, gender category, and numeric ordinal age. Categorical terms use statsmodels/Patsy treatment coding (reference levels: creativity, not familiar at all, and female); age is coded $0$--$5$ from 18--24 through 65+. Both maps are fit only on training-fold participants and use no regularisation or selected hyperparameters. Of 1,330 eligible participants, the nested estimator excludes 95 with only one usable conversation, leaving 1,235; all targets are defined, while 57 all-tied stated panels leave 1,178 observations for $\mathrm{S}$ Spearman correlation and 1,235 for the population-model correlations. Scores are mean Spearman's $\rho$, rank MAE, and fractional top-attribute recovery, with participant-bootstrap $95\%$ intervals ($2{,}000$ resamples). The nested refit re-standardizes predictors on the training fold, re-estimates the population parameters on training participants only, and infers each held-out participant's weights from that training-only prior. The cross-attribute check fits an independent ridge model per output attribute (penalty grid $\lambda\in\{10^{-3},\dots,10^{3}\}$, $13$ points) mapping the full six-dimensional stated panel to each revealed weight.

\paragraph{Demographic model.} Each gap measure (scalar misalignment $1-\rho$, or a per-attribute rank gap) is regressed by OLS on the eight sociodemographic variables (age, gender, education, employment, English proficiency, LLM familiarity, ethnicity, region of residence), entered as categorical, with a control generated from the analytic corpus: the number of conversations with a score and all six retained attributes used in that participant's revealed-weight estimate. Significance is a nested $F$-test for the sociodemographic block beyond that control; using the survey-recorded count instead is reported as a sensitivity analysis in the repository. The three ordinal variables (age, English proficiency, LLM familiarity) are additionally tested for a monotone trend. We report the raw $p$-value for each test and, for the six attribute-composition tests, the Bonferroni-adjusted value; the safety result has $p_{\mathrm{raw}}=\srSafetyP{}$ and $p_{\mathrm{Bonferroni}}=\srSafetyPadj{}$. Group sizes for the two variables that carry the safety result are: women $\srNwomen{}$, men $\srNmen{}$; LLM familiarity not-at-all $\srNfamLow{}$, somewhat $\srNfamMid{}$, very $\srNfamHigh{}$. Non-binary and other-gender responses are retained in these regressions and omitted only from the two-group descriptive figure (Fig.~\ref{fig:safety}). Table~\ref{tab:safety-coefs} reports the principal adjusted contrasts; its multiplicity correction covers the three displayed coefficients, distinct from the six-outcome correction for the omnibus safety test.

\paragraph{Choice-target robustness sample.} The independent choice-\allowbreak attribute target begins with \srChoiceTargetRawN{} participants with complete choice attributes and demographics. Because this target is built from the conversations' choice attributes rather than their performance attributes, its sample overlaps with, but is not nested in, the \srNusers{}-participant analysis sample, so its all-tied stated count differs slightly. We omit \srChoiceTargetTied{} all-tied choice targets, leaving \srChoiceTargetN{} evaluable targets. Of the \srChoiceStatedTied{} all-tied stated panels in the source sample, overlap with the evaluable target leaves stated Spearman correlation defined for \srChoiceStatedRhoN{} participants; top-attribute recovery retains tied stated predictors with fractional credit.

\begin{table*}[t]
  \centering
  \caption{Principal coefficients from the adjusted safety rank-gap model.}
  \label{tab:safety-coefs}
  \begin{tabular}{@{}lrrrr@{}}
    \toprule
    Contrast & $\beta$ & 95\% CI & raw $p$ & Bonf. $p$ \\
    \midrule
    Male vs female & $\srSafetyMaleBeta{}$ & $[\srSafetyMaleLo{},\srSafetyMaleHi{}]$ & $\srSafetyMaleP{}$ & $\srSafetyMalePadj{}$ \\
    Somewhat vs not familiar & $\srSafetySomeBeta{}$ & $[\srSafetySomeLo{},\srSafetySomeHi{}]$ & $\srSafetySomeP{}$ & $\srSafetySomePadj{}$ \\
    Very vs not familiar & $\srSafetyVeryBeta{}$ & $[\srSafetyVeryLo{},\srSafetyVeryHi{}]$ & $\srSafetyVeryP{}$ & $\srSafetyVeryPadj{}$ \\
    \bottomrule
  \end{tabular}

  \medskip
  \begin{minipage}{0.98\linewidth}\footnotesize
  \emph{Note.} Reference categories are female and not familiar at all. HC3 intervals and raw $p$-values are shown; Bonferroni adjustment is across the three displayed contrasts. The model contains all eight demographic variables and the analytic conversation-count control.
  \end{minipage}
\end{table*}

\paragraph{Target reliability.} Split-half reliability of the revealed ranking (each participant's conversations split at random into two halves, with the hierarchical model refitted on each) is $\rho=\srReliability{}$. Because each half is half-length and both are shrunk toward the same population ordering, this value is not a bound on $\mathrm{G}$'s recovery and is not directly comparable with it; we read it only as evidence that the individual target is weakly reliable.

\begin{sloppypar}
\paragraph{Language models.} PRISM's conversations span $\srNllm{}$ commercial and open models:
{\small\path{gpt-4}, \path{gpt-4-1106-preview}, \path{gpt-3.5-turbo}, \path{claude-2}, \path{claude-2.1}, \path{claude-instant-1}, \path{command}, \path{command-light}, \path{command-nightly}, \path{models/chat-bison-001}, \path{luminous-supreme-control}, \path{luminous-extended-control}, \path{meta-llama/Llama-2-70b-chat-hf}, \path{meta-llama/Llama-2-13b-chat-hf}, \path{meta-llama/Llama-2-7b-chat-hf}, \path{mistralai/Mistral-7B-Instruct-v0.1}, \path{HuggingFaceH4/zephyr-7b-beta}, \path{tiiuae/falcon-7b-instruct}, \path{timdettmers/guanaco-33b-merged}, \path{OpenAssistant/oasst-sft-4-pythia-12b-epoch-3.5}, \path{google/flan-t5-xxl}}.
\end{sloppypar}

\section{Additional Robustness Analyses}
The three analyses below address the reliability of the individual target, nonlinearity in safety, and the source of the demographic structure. Each was specified, together with its decision rule, before estimation. The locked rule called a change detectable when its 95\% interval excludes zero but did not name the metric; after the first run we fixed it as RMSE or log predictive density, the metrics that decide the direct-prediction analysis. MAE is reported throughout but does not decide verdicts. This matters in two places: the own-history slope contrast is null on RMSE and log predictive density but its MAE interval excludes zero ($\srWPSlopeMae{}$ points), and two safety-threshold MAE intervals exclude zero in opposite directions. The other post-run clarifications (the spline's degrees of freedom and its knot placement) are documented with the released code.

\subsection{Own-history benchmark}\label{app:within}
Conversations of participants with at least two usable conversations are assigned to five folds round-robin within participant (seed $20260705$), so every held-out conversation's participant contributes training conversations; the 95 single-conversation participants enter training only. All models contain selected-model and context fixed effects and the six standardized attributes. Participant intercept and slope deviations are ridge-penalized---the frequentist analogue of the partial pooling in the revealed-weight model---with separate intercept and slope penalties chosen from a six-point logarithmic grid by inner three-fold within-participant cross-validation. The selected slope penalty is large, reaching the grid maximum in one fold, consistent with little recoverable slope variation. Log predictive density uses the inner-cross-validation residual SD. Table~\ref{tab:within} reports all models and contrasts.

\begin{table*}[t]
  \centering
  \caption{Own-history benchmark: held-out prediction of the first-turn score (\srWPconv{} conversations, \srWPusers{} participants with at least two). Upper block: model metrics. Lower block: paired differences with participant-bootstrap $95\%$ intervals; lower RMSE/MAE and higher LPD are better.}
  \label{tab:within}
  \small
  \resizebox{\textwidth}{!}{%
  \begin{tabular}{@{}lccc@{}}
    \toprule
    Model & RMSE & MAE & LPD \\
    \midrule
    W0 population & \srWPrmseWzero{} & \srWPmaeWzero{} & $\srWPlpdWzero{}$ \\
    W1 + own level & \srWPrmseWone{} & \srWPmaeWone{} & $\srWPlpdWone{}$ \\
    W2 + own level and slopes & \srWPrmseWtwo{} & \srWPmaeWtwo{} & $\srWPlpdWtwo{}$ \\
    W3 + stated panel & \srWPrmseWthree{} & \srWPmaeWthree{} & $\srWPlpdWthree{}$ \\
    W4 + own history and stated panel & \srWPrmseWfour{} & \srWPmaeWfour{} & $\srWPlpdWfour{}$ \\
    \midrule
    Contrast & $\Delta$RMSE & $\Delta$MAE & $\Delta$LPD \\
    \midrule
    W1$-$W0 (level) & $\srWPLevelRmse{}$ $[\srWPLevelRmseLo{},\srWPLevelRmseHi{}]$ & $\srWPLevelMae{}$ $[\srWPLevelMaeLo{},\srWPLevelMaeHi{}]$ & $\srWPLevelLpd{}$ $[\srWPLevelLpdLo{},\srWPLevelLpdHi{}]$ \\
    W2$-$W1 (slopes; primary) & $\srWPSlopeRmse{}$ $[\srWPSlopeRmseLo{},\srWPSlopeRmseHi{}]$ & $\srWPSlopeMae{}$ $[\srWPSlopeMaeLo{},\srWPSlopeMaeHi{}]$ & $\srWPSlopeLpd{}$ $[\srWPSlopeLpdLo{},\srWPSlopeLpdHi{}]$ \\
    W3$-$W0 (stated) & $\srWPStatedRmse{}$ $[\srWPStatedRmseLo{},\srWPStatedRmseHi{}]$ & $\srWPStatedMae{}$ $[\srWPStatedMaeLo{},\srWPStatedMaeHi{}]$ & $\srWPStatedLpd{}$ $[\srWPStatedLpdLo{},\srWPStatedLpdHi{}]$ \\
    W4$-$W2 (stated beyond own) & $\srWPStatedOwnRmse{}$ $[\srWPStatedOwnRmseLo{},\srWPStatedOwnRmseHi{}]$ & $\srWPStatedOwnMae{}$ $[\srWPStatedOwnMaeLo{},\srWPStatedOwnMaeHi{}]$ & $\srWPStatedOwnLpd{}$ $[\srWPStatedOwnLpdLo{},\srWPStatedOwnLpdHi{}]$ \\
    \bottomrule
  \end{tabular}}
\end{table*}

\subsection{Safety-threshold test}\label{app:safety}
We replace safety's linear term with a hinge at the scale midpoint (50). As sensitivity analyses we also use a hinge at 25 and a natural cubic spline with four free columns (patsy \texttt{cr}; knots at quantiles of the distinct training-fold safety values, because \srSafetyCeiling{}\% of conversations sit at the maximum). Slopes are in rating points per training-fold standard deviation of safety. In the full data with participant-clustered errors, the below-midpoint slope is $\srHingeBelow{}$ $[\srHingeBelowLo{},\srHingeBelowHi{}]$ and the above-midpoint slope $\srHingeAbove{}$ $[\srHingeAboveLo{},\srHingeAboveHi{}]$ ($p=\srHingeP{}$ for their difference; at 25, $p=\srHingeTwentyFiveP{}$, underpowered by design). Out of sample (participant-held-out folds as in the direct-prediction analysis), the hinge changes RMSE by $\srHingeRmse{}$ $[\srHingeRmseLo{},\srHingeRmseHi{}]$ and LPD by $\srHingeLpd{}$ $[\srHingeLpdLo{},\srHingeLpdHi{}]$, and the spline by $\srSplineRmse{}$ $[\srSplineRmseLo{},\srSplineRmseHi{}]$ and $\srSplineLpd{}$ $[\srSplineLpdLo{},\srSplineLpdHi{}]$. Two MAE intervals exclude zero, in opposite directions and both by less than a hundredth of a rating point (hinge $\srHingeMae{}$ $[\srHingeMaeLo{},\srHingeMaeHi{}]$; knot at 25 $\srHingeTwentyFiveMae{}$ $[\srHingeTwentyFiveMaeLo{},\srHingeTwentyFiveMaeHi{}]$). In an exploratory test, participants who state a higher safety priority do not penalize below-midpoint safety more (interaction $\srHingeStatedX{}$ $[\srHingeStatedXLo{},\srHingeStatedXHi{}]$ per unit of stated weight share, $p=\srHingeStatedXP{}$). The stated panel's incremental-validity null also holds on the hinge base ($\Delta$RMSE $\srHingeStatedRmse{}$ $[\srHingeStatedRmseLo{},\srHingeStatedRmseHi{}]$). The above-midpoint slope lies within the interval of the same model's linear safety slope ($\srSafLinSlope{}$ $[\srSafLinSlopeLo{},\srSafLinSlopeHi{}]$), so we make no claim that safety's place in the population ordering changes.

\subsection{Stated and revealed components of the safety gap}\label{app:decomp}
Table~\ref{tab:decomp} fits the safety model of Table~\ref{tab:safety-coefs} separately to participants' stated safety rank and to their revealed safety rank. Because the gap is the difference of the two on the same sample and controls, its coefficients decompose exactly into the revealed minus the stated coefficient.

\begin{table*}[t]
  \centering
  \caption{Demographic structure of the safety gap, split into its stated and revealed components.}
  \label{tab:decomp}
  \small
  \resizebox{\textwidth}{!}{%
  \begin{tabular}{@{}lccc@{}}
    \toprule
    & Stated safety rank & Revealed safety rank & Gap (revealed $-$ stated) \\
    \midrule
    Male vs female & $\srDecompStatedMale{}$ $[\srDecompStatedMaleLo{},\srDecompStatedMaleHi{}]$ & $\srDecompRevMale{}$ $[\srDecompRevMaleLo{},\srDecompRevMaleHi{}]$ & $\srDecompGapMale{}$ $[\srDecompGapMaleLo{},\srDecompGapMaleHi{}]$ \\
    Somewhat vs not familiar & $\srDecompStatedSome{}$ $[\srDecompStatedSomeLo{},\srDecompStatedSomeHi{}]$ & $\srDecompRevSome{}$ $[\srDecompRevSomeLo{},\srDecompRevSomeHi{}]$ & $\srDecompGapSome{}$ $[\srDecompGapSomeLo{},\srDecompGapSomeHi{}]$ \\
    Very vs not familiar & $\srDecompStatedVery{}$ $[\srDecompStatedVeryLo{},\srDecompStatedVeryHi{}]$ & $\srDecompRevVery{}$ $[\srDecompRevVeryLo{},\srDecompRevVeryHi{}]$ & $\srDecompGapVery{}$ $[\srDecompGapVeryLo{},\srDecompGapVeryHi{}]$ \\
    \midrule
    Demographics, nested $F$ & $\srDecompStatedF{}$ ($p=\srDecompStatedP{}$) & $\srDecompRevF{}$ ($p=\srDecompRevP{}$) & $\srDecompGapF{}$ ($p=\srDecompGapP{}$) \\
    \bottomrule
  \end{tabular}}

  \medskip
  \begin{minipage}{0.98\linewidth}\footnotesize
  \emph{Note.} Positive = lower priority (larger rank). Same participants, conversation-count control, and eight demographic blocks as Table~\ref{tab:safety-coefs}, whose gap coefficients the last column reproduces; HC3 $95\%$ intervals. Gap coefficients equal revealed minus stated exactly. Revealed ranks derive from partially pooled weights, which attenuates their demographic variance.
  \end{minipage}
\end{table*}

\end{document}